\documentclass[aps,prx,twocolumn,nofootinbib,floatfix,longbibliography]{revtex4-1}
\usepackage{graphicx}
\usepackage{amsmath,amssymb}
\usepackage{bm}
\usepackage{booktabs}
\usepackage[colorlinks=true,linkcolor=blue,citecolor=blue,urlcolor=blue]{hyperref}
\usepackage{xcolor}
\graphicspath{{figures/}}
\AtBeginDocument{\setcitestyle{numbers,square,comma}}

\newcommand{\q}{{\bm q}}
\newcommand{\p}{{\bm p}}
\newcommand{\A}{{\bm A}}
\newcommand{\E}{{\bm E}}
\newcommand{\jj}{{\bm j}}
\newcommand{\vv}{{\bm v}}
\newcommand{\DZ}{\Delta_{Z}}
\newcommand{\DSO}{\Delta_{\rm SO}}
\newcommand{\cS}{\mathcal{S}}
\newcommand{\cL}{\mathcal{L}}
\newcommand{\cA}{\mathcal{A}}
\newcommand{\cK}{\mathcal{K}}
\newcommand{\Tr}{\mathrm{Tr}}
\newcommand{\dd}{\hat\partial}

\begin{document}

\title{Photogalvanic effect in Ising superconductors}

\author{Alex Levchenko}
\affiliation{Department of Physics, University of Wisconsin-Madison, Madison, Wisconsin 53706, USA}

\date{December 9, 2026}

\begin{abstract}
We develop a theory of the second-order electromagnetic response of a
disordered Ising superconductor below the transition temperature. The
model describes a monolayer transition metal dichalcogenide with
trigonally warped bands, Ising spin-orbit coupling, short-range
disorder, and an out-of-plane Zeeman field. We derive the Keldysh
nonlinear sigma model for this system. The warping generates one
additional term in the action, which is cubic in the gradients of the
matrix field. We solve the self-consistency problem for the order
parameter in the Zeeman field and obtain the current density to second
order in the vector potential. The result describes the photogalvanic
effect, second-harmonic generation, and the nonreciprocal superfluid density. 
The latter is related by thermodynamics to a magnetoelectric effect that is cubic in the supercurrent.
The response is carried by thermally excited quasiparticles.
We explore it over the whole phase diagram, which contains second-order
and first-order transitions separated by a tricritical point. Near the
second-order line the dependence on the Zeeman field is nonmonotonic.
At low temperatures the response grows exponentially with the field and
vanishes discontinuously at the first-order transition. The rectified
current changes sign as a function of frequency and has a logarithmic
singularity, which is regularized by depairing, including the depairing
produced by the driving field.
\end{abstract}

\maketitle

\section{Introduction}\label{sec:intro}

Conductors without an inversion center generate a direct current under
uniform illumination. This photogalvanic effect (PGE), also known as
the bulk photovoltaic effect, is a response of second order in the
electric field of the
light~\cite{Belinicher1980,SturmanFridkin}. Its counterpart at the
doubled frequency is second-harmonic generation (SHG). Interest in both
effects has grown with the discovery of materials in which they are
controlled by the geometry and topology of the electron bands. Examples
are the shift and injection
currents~\cite{vonBaltz1981,Sipe2000,Morimoto2016} and the nonlinear
Hall effect due to the Berry-curvature dipole~\cite{Sodemann2015}.
Photocurrents and nonreciprocal transport are now widely used as probes
of symmetry in quantum
materials~\cite{Tokura2018,Orenstein2021,Ma2023,Nagaosa2024}.

Superconductors add a new element to this field. The condensate
responds to the vector potential without dissipation, and in a
noncentrosymmetric superconductor this response has a nonreciprocal
part that has no analog in the normal state. In transport, broken
inversion symmetry manifests itself in the magnetochiral anisotropy of
the resistance near the transition~\cite{Wakatsuki2017,Itahashi2020}
and in the superconducting diode effect~\cite{Ando2020,Nadeem2023,Shaffer2025}. In
optics, SHG gave evidence for a phase with broken inversion symmetry in
the pseudogap region of a cuprate superconductor~\cite{Zhao2017}.
Terahertz SHG was observed in NbN films with an injected
supercurrent~\cite{Nakamura2020} and in Nb$_3$Sn films driven by
multicycle pulses~\cite{Vaswani2020}. In both cases the inversion
symmetry is broken by the superflow. The third-harmonic response of
conventional superconductors has been studied extensively in connection
with the amplitude mode of the order
parameter~\cite{Matsunaga2014,Shimano2020}.

The existing theory of second-order responses in superconductors can be
divided into four groups. The first group considers clean systems
described by Bogoliubov--de~Gennes Hamiltonians. The authors of
Ref.~\cite{Xu2019} showed that in a system with inversion and
time-reversal symmetries optical transitions between the particle-hole
bands require an order parameter that breaks the inversion symmetry.
They computed the shift current and SHG for model systems. A general
theory of the nonreciprocal optical response was formulated in
Refs.~\cite{Watanabe2022,Watanabe2022Meissner}. It contains
contributions that scale with the frequency $\omega$ as $\omega^{-2}$
and $\omega^{-1}$ at low frequency. These contributions are related to
the nonreciprocal superfluid density and to a derivative of the Berry
curvature, respectively.
Later works established the conditions on the pairing state under which
the response is finite~\cite{Tanaka2023}, analyzed Rashba
superconductors in a magnetic field~\cite{Tanaka2024}, considered
multiorbital models of transition metal dichalcogenides with
topological phases~\cite{Raj2024}, and discussed the effect of the
subgap photocurrent on the current-phase
relation~\cite{Matsyshyn2024,Matsyshyn2025}. Second-order responses
induced by a supercurrent were studied in
Refs.~\cite{Huang2023,Papaj2022,Crowley2022}, with attention to gauge
invariance in Ref.~\cite{Huang2023}. In these works the response
originates from the interband coherence of Bogoliubov quasiparticles.
Scattering is either absent or is included through a phenomenological
relaxation rate.

The second group addresses the regime of superconducting fluctuations
above the transition temperature $T_c$. The nonreciprocal
paraconductivity was derived from the time-dependent Ginzburg-Landau
(TDGL) theory with cubic gradient
terms~\cite{Wakatsuki2017,Wakatsuki2018,Hoshino2018}. The PGE and SHG
of fluctuating Cooper pairs in Ising superconductors were studied in
Refs.~\cite{Kovalev2021,Parafilo2022,Sonowal2023}. The effects of
disorder, the interference (Maki-Thompson) contribution, and the
kinetic counterparts of the Lifshitz invariants were analyzed in
Refs.~\cite{deMiranda2026LTP,deMiranda2026PRB,deMiranda2026AoP,Liu2026}.
An enhanced nonlinear Hall effect by Cooper pair fluctuations near the transition
was analyzed in a diagrammatic theory of Ref. \cite{Dong2025}. 
A review of photogalvanic and photon-drag phenomena based on the TDGL
theory is given in Ref.~\cite{Mironov2025}.

The third group addresses the nonlinear response of disordered
centrosymmetric superconductors below $T_c$, in particular within the
Keldysh-Usadel
framework~\cite{Derendorf2024,Li2024,Li2024b}; see also
Refs.~\cite{Silaev2019,Murotani2019,Tsuji2020,Seibold2021}. Extensions
to $d$-wave pairing were considered in
Refs.~\cite{Awelewa2025,Steineman2026}.
In such systems the order parameter responds to the field in the second
order. Its time-averaged part changes because of the redistribution of
quasiparticles (Eliashberg effect~\cite{Eliashberg1970}), and its
oscillating part is the driven amplitude mode. The current acquires a
correction of the third order. A second-order current is forbidden by
symmetry.

The fourth group includes related studies of nonlinear responses.
The gauge-invariant analysis of clean films in
Ref.~\cite{Radkevich2022} shows that the second-order response to a
uniform field vanishes, so that a photoinduced current requires oblique
incidence; see also Ref.~\cite{Yang2019}. A photoinduced Hall
supercurrent in a superconductor with a built-in supercurrent was
predicted in Ref.~\cite{Parafilo2023}. The inverse Faraday effect in a
disordered superconductor was considered in Ref.~\cite{Dzero2024}. The
authors of Ref.~\cite{Smith2021} found a contribution to the microwave
conductivity of noncentrosymmetric superconductors in an in-plane
magnetic field that is proportional to the inelastic relaxation time.
The nonlinear sigma model of diffusive superconductors was extended to
systems with spin-orbit scattering~\cite{Virtanen2021}, with intrinsic
spin-orbit coupling~\cite{Virtanen2022}, and with unconventional
magnetic order~\cite{Kokkeler2025,Heras2026}. These works address
magnetoelectric phenomena, such as the spin Hall and spin-galvanic
effects and anomalous supercurrents. The additional terms of the action
found there contain one or two gradients of the matrix field, and the
rectified current was not considered.

The intrinsic second-order response of a disordered noncentrosymmetric
superconductor below $T_c$ has not been considered so far. This regime
is relevant for experiments. In gated MoS$_2$~\cite{Lu2015,Saito2016},
which together with atomic layers of NbSe$_2$~\cite{Xi2016} is a
prototypical Ising superconductor, the elastic scattering rate exceeds
the gap. In this paper we develop the theory for an Ising superconductor.
We use the band model of a monolayer transition metal dichalcogenide
(TMD) of Ref.~\cite{Wakatsuki2017}, which was extended to include
disorder in Ref.~\cite{deMiranda2026PRB}. Inversion symmetry is broken
by the trigonal warping of the bands. Time-reversal symmetry is broken
by an out-of-plane Zeeman field, which may be due to a magnetic field
or to an exchange field.

Our results are as follows. We derive the Keldysh nonlinear sigma model
(NLSM)~\cite{Feigelman2000,Kamenev2009} for this system. The trigonal
warping generates a single new term, which contains three gradients of
the matrix field $Q$. This term changes the matrix current of the
Usadel equation~\cite{Usadel1970} and produces a current of second
order in the vector potential. At this order the current is determined
by the equilibrium saddle point, and the dynamics of the order
parameter does not enter. We solve the saddle-point and
self-consistency equations in the presence of the Zeeman field. The
resulting phase diagram contains a line of second-order transitions and
a line of first-order transitions, which meet at a tricritical point.
We then reduce the second-order current to a single integral over the
energy. This expression contains the nonreciprocal superfluid density
as its static limit, the PGE, and the SHG. The response is carried by
thermally excited quasiparticles and vanishes at zero temperature. We
find that the dependence on the Zeeman field is linear only in weak
fields. Near the second-order transition it is nonmonotonic. At low
temperatures the response is thermally activated with a field-dependent
activation energy, and it vanishes discontinuously at the first-order
transition. The rectified current changes sign as a function of
frequency. It has a logarithmic singularity that originates from the
gap-edge singularity of the density of states. We show that the model
contains an intrinsic regularization of this singularity, which is the
depairing produced by the driving field.

The paper is organized as follows. In Sec.~\ref{sec:model} we formulate
the model, analyze its symmetry, and present the sigma-model action
together with the saddle-point equation and the expression for the
current. Section~\ref{sec:results} contains the results. We first
discuss the equilibrium state and the phase diagram
(Sec.~\ref{sec:eq}), then derive the second-order current
(Sec.~\ref{sec:current}), and analyze the nonreciprocal superfluid
density (Sec.~\ref{sec:static}), the PGE (Sec.~\ref{sec:pge}), the SHG
(Sec.~\ref{sec:shg}), and the depairing by the drive
(Sec.~\ref{sec:gammaA}). In Sec.~\ref{sec:disc} we give numerical
estimates and discuss the limitations of the theory and other
mechanisms. The derivation of the action is presented in
Appendix~\ref{app:grad}, the saddle-point equation and the current in
Appendix~\ref{app:var}, and the derivation from the Eilenberger
equation, together with the extension to arbitrary disorder strength,
in Appendix~\ref{app:eil}. We use units with $\hbar=k_B=c=1$.

\section{Model}\label{sec:model}

\subsection{Band structure and symmetry}

We consider electrons in the two valleys $K$ and $K'$ of a monolayer
TMD with the dispersion~\cite{Wakatsuki2017,deMiranda2026PRB}
\begin{equation}
\xi_{\bm k\sigma\zeta}=\frac{k^2}{2m}+\zeta\lambda f_{\bm k}-\sigma\DZ-\sigma\zeta\DSO-\mu .
\label{eq:band}
\end{equation}
Here $\bm k$ is the momentum measured from the valley center,
$\sigma=\pm$ is the spin projection on the axis normal to the layer,
$\zeta=\pm$ labels the valleys, $\mu$ is the chemical potential, $\DSO$
is the Ising spin-orbit splitting~\cite{Xiao2012}, and $\DZ$ is the
Zeeman energy of an out-of-plane field. The trigonal warping is
described by
\begin{equation}
f_{\bm k}=k_x^3-3k_xk_y^2=t_{ijk}k_ik_jk_k ,
\label{eq:fk}
\end{equation}
where the symmetric tensor $t_{ijk}$ has the nonzero components
$t_{xxx}=1$ and $t_{xyy}=t_{yxy}=t_{yyx}=-1$. Summation over repeated
indices is implied. The electrons are scattered by a short-range
potential that does not change the valley and the spin. The scattering
rate is $1/\tau=2\pi\nu n_{\rm i}U^2$, where $\tau$ is the elastic scattering time,
$\nu=m/2\pi$ is the density of states per spin and valley, $n_{\rm i}$
is the impurity concentration, and $U$ is the strength of the
potential. The pairing interaction is local and attractive. It pairs
electrons of opposite spins from opposite valleys in the singlet
state with the order parameter $\Delta$.

The point group of the layer is $D_{3h}$. Its vertical mirror
planes interchange the valleys. In Eq.~\eqref{eq:fk} the $x$ axis is
directed along the line $\Gamma K$, and one of the mirror planes is
normal to it. The out-of-plane field is odd under the reflection in this
plane. For an electric field in the plane the symmetry then allows one
second-order current that is odd in the out-of-plane field,
\begin{equation}
j_i\propto\DZ\,t_{ijk}E_jE_k,\qquad \bm F(\E)\equiv(E_x^2-E_y^2,\,-2E_xE_y),
\label{eq:F}
\end{equation}
so that $\jj\propto\DZ\bm F$.
Since $t_{ijj}=0$, the current vanishes for unpolarized and for
circularly polarized light at normal incidence. The rectified current
is determined by the linear polarization.

The model \eqref{eq:band} has a higher symmetry than the crystal. At
$\DZ=0$ time reversal gives
$\xi_{\bm k\sigma\zeta}=\xi_{-\bm k,-\sigma,-\zeta}$. The model has a
single band and conserves the spin projection. For this reason the
unitary transformation
\begin{equation}
\mathcal U:\quad c_{\bm k\sigma\zeta}\to c_{-\bm k,-\sigma,-\zeta}
\label{eq:U}
\end{equation}
is a symmetry of the kinetic energy and of the disorder ensemble.
Combined with a uniform gauge rotation, it is also a symmetry of the
pairing term. The current and the vector potential are odd under
$\mathcal U$. Therefore $\jj[\A]=-\jj[-\A]$, and all responses of even
order vanish at $\DZ=0$. In a real crystal a second-order response in
zero field is possible due to the Berry curvature of the bands and to
skew scattering, which are not included in Eq.~\eqref{eq:band}.
By symmetry this current has the form
$\jj\propto\hat{\bm z}\times\bm F$. It is perpendicular to the current
\eqref{eq:F} for any linear polarization, and it does not change sign
together with the field. The
Zeeman term breaks $\mathcal U$. The second-order current of the model
is therefore odd in $\DZ$. We show below that it is also odd in $\lambda$
and in $\DSO$.

\subsection{Pairing channels}

\begin{figure}[t]
\centering
\includegraphics[width=0.92\columnwidth]{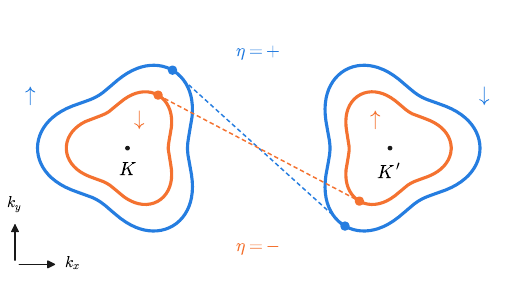}
\caption{Fermi lines of the model \eqref{eq:band} in the valleys $K$
and $K'$. The trigonal warping has opposite signs in the two valleys.
The Ising spin-orbit coupling splits the Fermi lines of the two spin
projections. Pairing takes place in two decoupled channels. The channel
$\eta=+$ contains the states $(K\!\uparrow,K'\!\downarrow)$, and the
channel $\eta=-$ contains the states $(K'\!\uparrow,K\!\downarrow)$.
Dashed lines connect the states with momenta $\p$ and $-\p$ that form a
pair. The warping is exaggerated.}
\label{fig:model}
\end{figure}

It is assumed that disorder does not mix valleys and spins, namely we neglect inter-valley and spin-flip processes. 
The electrons therefore pair in two decoupled channels $\eta=\pm$ (Fig.~\ref{fig:model}). The
channel $\eta=+$ contains the states $(K\!\uparrow,K'\!\downarrow)$,
and the channel $\eta=-$ contains the states
$(K'\!\uparrow,K\!\downarrow)$. For the Nambu spinor
$\Psi_\eta=(c_{\uparrow}(\p),\,c^\dagger_{\downarrow}(-\p))^T$ of the
channel $\eta$ the mean-field Hamiltonian is
\begin{equation}
H_\eta=\xi_\eta(\hat\p-e\A\hat\tau_3)\,\hat\tau_3-\DZ+\Delta\hat\tau_1,
\label{eq:Heta}
\end{equation}
\begin{equation}
\xi_\eta(\p)=\frac{p^2}{2m}+\eta\lambda f_{\p}-\mu_\eta,\qquad \mu_\eta=\mu+\eta\DSO ,
\label{eq:xieta}
\end{equation}
where $\hat\tau_{1,2,3}$ are the Pauli matrices in the Nambu space (not to be confused with the scattering time $\tau$) and $\A$
is the vector potential. Two properties of Eq.~\eqref{eq:Heta}
determine the structure of the theory.

First, the Zeeman term is proportional to the unit matrix in the Nambu
space. It shifts all energies of the channel,
$\epsilon\to\epsilon+\DZ$, and has no other effect. This is a
consequence of the conservation of the spin projection.

Second, both electrons of a pair have the same dispersion
$\xi_\eta(\p)$, and this dispersion is not even in the momentum. Each
channel is thus a superconductor with a noncentrosymmetric Fermi line.
In the quasiclassical description the channel is characterized by the
density of states $\nu$, the diffusion coefficient
$D_\eta=\mu_\eta\tau/m$, and the third moment of the velocity
on the Fermi line,
\begin{equation}
T^\eta_{ijk}\equiv\langle v_iv_jv_k\rangle_\eta=6\,\eta\lambda\mu_\eta^2\,t_{ijk}.
\label{eq:T3}
\end{equation}
The average is taken over the warped Fermi line with the local density
of states as the weight, to the first order in $\lambda$. The third
moments of the two channels have opposite signs, and their sum is
\begin{equation}
\sum_{\eta=\pm} T^\eta_{ijk}=24\lambda\mu\DSO\,t_{ijk}.
\label{eq:T3sum}
\end{equation}
All quantities that are linear in $T^\eta_{ijk}$ are thus proportional
to the Ising splitting after the summation over the channels.

\subsection{Sigma model}

To describe the disordered superconductor we use the Keldysh
NLSM~\cite{Feigelman2000,Kamenev2009}. The derivation follows the
standard steps. One averages over the disorder, decouples the resulting
quartic term with the matrix field $\check Q$, integrates out the
electrons, and expands the action in the gradients of $\check Q$ on the
manifold $\check Q^2=1$. The new element is that the dispersion
$\xi_\eta(\p)$ is not even in $\p$, so that the gradient expansion
contains a term of the third order. The details are given in
Appendix~\ref{app:grad}. The result is
\begin{align}
S=\frac{i\pi\nu}{4}\sum_{\eta=\pm}\Tr\Big\{&D_\eta(\dd\check Q_\eta)^2
+4i\check H\check Q_\eta\nonumber\\
&+\tau^2\,T^\eta_{ijk}\,\check Q_\eta\,\dd_i\check Q_\eta\,\dd_j\dd_k\check Q_\eta\Big\}+S_\Delta .
\label{eq:action}
\end{align}
Here $\check Q_\eta$ is a matrix in the Keldysh and Nambu spaces of the
channel $\eta$ and in the time variables,
\begin{equation}
\check H=(\epsilon+\DZ)\hat\tau_3+\hat\Delta,\qquad
\dd\check Q=\nabla\check Q-ie[\A\hat\tau_3,\check Q],
\label{eq:Hcheck}
\end{equation}
$\hat\Delta=i\hat\tau_2\Delta$ for a real order parameter, and $S_\Delta$
is the term quadratic in $\Delta$ that arises from the decoupling of
the pairing interaction. The trace includes the integration over
space and time. The first two terms in Eq.~\eqref{eq:action} are the
standard ones~\cite{Kamenev2009}. The third term is due to the trigonal
warping. It is the only invariant with three gradients. The other
candidates either vanish because of the constraint $\check Q^2=1$ or
reduce to total derivatives (Appendix~\ref{app:var}). The Zeeman field
does not appear in the third term. It enters the action only as the
shift of the energy in $\check H$.

Variation of the action \eqref{eq:action} with respect to
$\check Q_\eta$ under the constraint gives the saddle-point equation.
For each channel it has the form of the Usadel
equation~\cite{Usadel1970},
\begin{equation}
\dd_i\check{\mathcal J}_i=i\big[\check H,\check Q\big],
\label{eq:Usadel}
\end{equation}
with the matrix current
\begin{equation}
\check{\mathcal J}_i=-D\,\check Q\dd_i\check Q+\tau^2T_{ijk}\Big[\dd_j\dd_k\check Q+\tfrac32\,\check Q\,\dd_j\check Q\,\dd_k\check Q\Big].
\label{eq:J}
\end{equation}
We omitted the channel index. The order parameter obeys the usual
self-consistency equation, which follows from the variation with
respect to $\Delta$. The electric current is obtained by the variation
with respect to the quantum component of the vector potential
(Appendix~\ref{app:var}),
\begin{equation}
\jj(t)=-\frac{\pi e\nu}{2}\sum_{\eta}\Tr_N\big[\hat\tau_3\,\check{\bm{\mathcal J}}_\eta^{K}(t,t)\big],
\label{eq:current}
\end{equation}
where the superscript $K$ denotes the Keldysh component and $\Tr_N$ is
the trace in the Nambu space. The first term of Eq.~\eqref{eq:J} gives
the normal-state conductivity $\sigma_N=2e^2\nu(D_++D_-)$.

Equations \eqref{eq:Usadel} and \eqref{eq:J} can also be derived from
the Eilenberger equation~\cite{Eilenberger1968,Larkin1969} by an
expansion in the anisotropy of the quasiclassical Green's function to
the second order (Appendix~\ref{app:eil}). The second term of the
matrix current \eqref{eq:J} is then the contribution of the second
angular harmonic. This derivation confirms the coefficient $3/2$, which
is also required for the consistency of Eq.~\eqref{eq:Usadel} with the
constraint $\check Q^2=1$.

Sigma models of superconductors without inversion symmetry were
developed earlier in connection with magnetoelectric effects. For
spin-orbit scattering by impurities~\cite{Virtanen2021} and for
intrinsic spin-orbit coupling that is linear in the momentum and enters
the theory as an SU(2) gauge field~\cite{Virtanen2022}, the action
acquires terms of the form
$\Tr[\check X\check Q\,\dd_i\check Q\,\dd_j\check Q]$, where the matrix
$\check X$ is determined by the spin Hall angle or by the SU(2) field
strength. Terms with one or two gradients and with tensor coefficients
fixed by the spin space group describe altermagnets and other
unconventional magnets~\cite{Kokkeler2025,Heras2026}. These terms are
absent in the model \eqref{eq:band}. The Ising spin-orbit coupling does
not depend on the momentum within a valley. It acts as a spin-dependent
shift of the chemical potential and has no field strength. The disorder
conserves the spin, and the point group $D_{3h}$ is not gyrotropic,
which excludes a coupling of the spin to the first gradient of
$\check Q$. In addition, a term with two covariant derivatives gives for
a uniform field a matrix current that is linear in the vector
potential. Such a term affects the linear response and does not
contribute to the current of the second order
(Sec.~\ref{sec:current}). The warping term of Eq.~\eqref{eq:action} is
of a different type. It contains three covariant derivatives and the
tensor $t_{ijk}$ of the third rank, and it appears in the leading order
of the quasiclassical expansion. Like the spin Hall term of
Ref.~\cite{Virtanen2022}, it is odd under the electron-hole
transformation $\xi_{\p}\to-\xi_{\p}$, which leaves the diffusion term
invariant.

The theory is valid in the quasiclassical regime, in which the
temperature $T$, the gap, the frequency $\omega$, and
$1/\tau$ are small compared with $\mu$. We keep the first
order in $\lambda$ and in $\DSO/\mu$. The diffusive expansion requires
$T\tau$, $\Delta\tau$, and $\omega\tau$ to
be small. The extension to arbitrary values of these parameters for
uniform fields is given in Appendix~\ref{app:eil}.

\section{Results}\label{sec:results}

\subsection{Equilibrium state and phase diagram}\label{sec:eq}

In equilibrium and in the absence of the electromagnetic field the
saddle point is uniform, and Eq.~\eqref{eq:Usadel} reduces to
$[\check H,\check Q]=0$. We parametrize the retarded component as
\begin{equation}
Q^{R}_\epsilon=\cosh\theta_\epsilon\,\hat\tau_3+\sinh\theta_\epsilon\,i\hat\tau_2 .
\label{eq:param}
\end{equation}
The advanced component has the same form with
$\theta^A=(\theta^R)^*+i\pi$, and the Keldysh component is
$Q^K_\epsilon=(Q^R_\epsilon-Q^A_\epsilon)\tanh(\epsilon/2T)$. Since the
Zeeman term in $\check H$ is a shift of the energy, the solution in
both channels is the BCS spectral angle with a shifted argument,
$\theta_\eta(\epsilon)=\theta(\epsilon+\DZ)$. The densities of states of
the two spin projections are
\begin{equation}
N_{\sigma}(\epsilon)=\nu\,{\rm Re}\cosh\theta(\epsilon+\sigma\DZ).
\label{eq:dos}
\end{equation}
The coherence peaks of the two spin projections are split by $2\DZ$,
as in thin films in a parallel field~\cite{Meservey1994,Bergeret2018}.
In the present model each peak remains a square-root singularity. The
Zeeman field does not round the gap edge, because the band
Hamiltonian, the disorder potential, and the pairing interaction
conserve the spin projection.

We show in Sec.~\ref{sec:pge} that the square-root singularity leads to
a logarithmic divergence of the rectified current. In a real sample the
gap edge is rounded by depairing. For this reason we include in the
saddle-point equation a depairing rate $\Gamma$ of the
Abrikosov-Gor'kov type~\cite{Abrikosov1961,Maki1969}. Such a term is
produced, for example, by a superflow and conserves the spin
projection. In Sec.~\ref{sec:gammaA} we show that the model itself
generates a term of this form in the presence of the driving field. In
the Matsubara representation,
$Q(\epsilon_n)=\cos\theta_n\hat\tau_3+\sin\theta_n\hat\tau_1$ with
$\epsilon_n=\pi T(2n+1)$, the saddle-point equation and the
self-consistency equation read
\begin{equation}
\Delta\cos\theta_n-(\epsilon_n+i\DZ)\sin\theta_n-\Gamma\sin\theta_n\cos\theta_n=0,
\label{eq:saddleM}
\end{equation}
\begin{equation}
\ln\frac{T_{c0}}{T}=2\pi T\sum_{n\ge0}\Big[\frac1{\epsilon_n}-{\rm Re}\,\frac{\sin\theta_n}{\Delta}\Big],
\label{eq:gap}
\end{equation}
where $T_{c0}$ is the transition temperature at $\DZ=0$ and $\Gamma=0$.
The difference of the free energies of the superconducting and normal
states is
\begin{align}
\frac{F_s-F_n}{2\nu}={}&\Delta^2\ln\frac{T}{T_{c0}}+2\pi T\sum_{n\ge0}{\rm Re}\Big[\frac{\Delta^2}{\epsilon_n}-2\Delta\sin\theta_n\nonumber\\
&-2(\epsilon_n+i\DZ)(\cos\theta_n-1)+\Gamma\sin^2\theta_n\Big].
\label{eq:free}
\end{align}
It is stationary with respect to $\theta_n$ and $\Delta$ on the
solutions of Eqs.~\eqref{eq:saddleM} and \eqref{eq:gap}. The
equilibrium gap $\Delta(T,\DZ)$ is the solution with the lowest free
energy, provided that $F_s<F_n$. On the real axis the spectral angle
$\theta(\epsilon)$ obeys
\begin{equation}
\epsilon\sinh\theta-\Delta\cosh\theta+i\Gamma\sinh\theta\cosh\theta=0 .
\label{eq:saddleR}
\end{equation}
The density of states that follows from Eq.~\eqref{eq:saddleR} has a
gap $\epsilon_g=\Delta[1-(\Gamma/\Delta)^{2/3}]^{3/2}$ and a rounded
peak above it~\cite{Maki1969}. At the mean-field level there are no states below
$\epsilon_g$. This property is important at low temperatures, when the
occupation of the states with $|\epsilon|<\DZ$ differs strongly for the
two spin projections.

\begin{figure*}[t]
\centering
\includegraphics[width=0.98\textwidth]{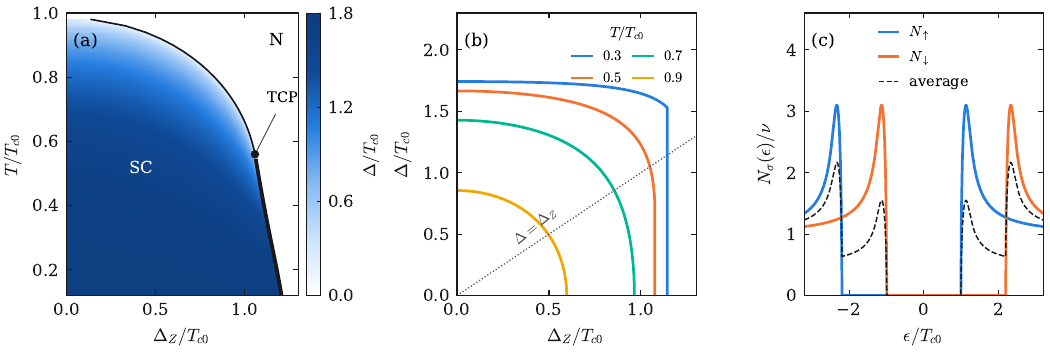}
\caption{Equilibrium state in the Zeeman field. (a) Order parameter
$\Delta(T,\DZ)$ in the superconducting (SC) region of the phase
diagram. The thin line is the second-order transition to the normal
(N) state, the thick line is the first-order transition, and the dot is
the tricritical point (TCP). (b) Order parameter as a function of the
Zeeman energy at several temperatures. (c) Densities of states of the
two spin projections, Eq.~\eqref{eq:dos}, at $T=0.3\,T_{c0}$ and
$\DZ=0.6\,T_{c0}$. The depairing rate is $\Gamma=0.02\,T_{c0}$.}
\label{fig:phase}
\end{figure*}

The solution of Eqs.~\eqref{eq:saddleM}--\eqref{eq:free} gives the
phase diagram of a superconductor with a paramagnetic
limit~\cite{Sarma1963,Maki1964}, which is shown in
Fig.~\ref{fig:phase}(a). At high temperatures the transition to the
normal state is of the second order. This line ends at the tricritical
point $T^*\simeq0.56\,T_{c0}$, $\DZ^*\simeq1.07\,T_{c0}$. At lower
temperatures the transition is of the first order. At $T=0$ and
$\Gamma=0$ it takes place at the Clogston-Chandrasekhar
field~\cite{Clogston1962,Chandrasekhar1962} $\DZ=\Delta_0/\sqrt2$,
where $\Delta_0=1.76\,T_{c0}$. Near the first-order line the order
parameter remains close to its zero-field value up to the transition
[Fig.~\ref{fig:phase}(b)]. We consider the equilibrium branch and do
not discuss the metastable states. We also do not consider the state
with a modulated order parameter, which is suppressed by
disorder~\cite{Aslamazov1969}. Figure~\ref{fig:phase}(c) shows the
spin-resolved densities of states. In the numerical calculations of
this section we use $\Gamma=0.02\,T_{c0}$. The dependence of the
results on $\Gamma$ is discussed in Sec.~\ref{sec:pge}.

\subsection{Current of the second order}\label{sec:current}

We now consider a uniform field described by the vector potential
$\A(t)=\sum_\omega\A_\omega e^{-i\omega t}$ and expand the saddle point
in powers of $\A$, $\check Q=\check Q_0+\check Q^{(1)}+\check Q^{(2)}+\ldots$.
For a uniform state $\dd_iX=-ie[A_i\hat\tau_3,X]$, and the left-hand side
of Eq.~\eqref{eq:Usadel} is $-ie[A_i\hat\tau_3,\check{\mathcal J}_i]$. The
matrix current \eqref{eq:J} vanishes in the uniform state at $\A=0$.
Therefore the Usadel equation has no source in the first order, and
$\check Q^{(1)}=0$. The order parameter is not perturbed in this order
either. In the second order the source is produced by the first term
of Eq.~\eqref{eq:J} and equals
$e^2D[A_i\hat\tau_3,\check Q_0[A_i\hat\tau_3,\check Q_0]]$. This source is
proportional to the scalar $A_i(\omega_1)A_i(\omega_2)$ and coincides
with the one in a centrosymmetric
superconductor~\cite{Derendorf2024,Li2024}. The correction
$\check Q^{(2)}$ contains the change of the spectral functions, the
nonequilibrium distribution of quasiparticles, and the response of the
order parameter at zero frequency and at the frequency $2\omega$.
These corrections contribute to the current in the third order through
the first term of Eq.~\eqref{eq:J} and in the fourth order through the
second term.

The current of the second order is thus given by the second term of
Eq.~\eqref{eq:J} evaluated at the equilibrium saddle point,
\begin{align}
\check{\mathcal J}^{(2)}_i=-e^2\tau^2T_{ijk}\Big\{&[A_j\hat\tau_3,[A_k\hat\tau_3,\check Q_0]]\nonumber\\
&+\tfrac32\,\check Q_0[A_j\hat\tau_3,\check Q_0][A_k\hat\tau_3,\check Q_0]\Big\}.
\label{eq:J2}
\end{align}
This statement has a simple origin in symmetry. The quantities that are
determined self-consistently are the modulus of the order parameter,
the isotropic part of the distribution function, and the scalar
potential. They are scalars with respect to the threefold rotation,
and the equilibrium state contains no in-plane vector. Hence they are
not perturbed in the first order in $\A$. Their changes in the second
order are proportional to $\A\cdot\A$ and do not produce a current in
the absence of another vector. The same argument applies at arbitrary
disorder strength (Appendix~\ref{app:eil}). It does not apply in the
presence of a supercurrent or an in-plane field, when the order
parameter couples to the field linearly~\cite{Moor2017,Nakamura2020}.

The first term in Eq.~\eqref{eq:J2} is a second difference of
$\check Q_0^K$ in the energy variable. It vanishes after the
integration over the energy. The second term gives for one channel
\begin{align}
&j_i(\Omega)={}\tfrac38\,e^3\nu\tau^2\,T_{ijk}A_j(\omega_1)A_k(\omega_2)\nonumber\\
&\times\!\int\!d\epsilon\,\Tr_N\hat\tau_3\Big[Q_{\epsilon}\tilde Q_{\epsilon-\omega_1}Q_{\epsilon-\Omega}
-Q_{\epsilon}-Q_{\epsilon-\Omega}+\tilde Q_{\epsilon-\omega_1}\Big]^K ,
\label{eq:jraw}
\end{align}
where $\Omega=\omega_1+\omega_2$, $\tilde Q=\hat\tau_3Q\hat\tau_3$, and the
expression has to be symmetrized in $\omega_1$ and $\omega_2$. With the
parametrization \eqref{eq:param} the trace of the triple product is
$\tfrac12\Tr_N\hat\tau_3[Q_1\tilde Q_2Q_3]=\cosh(\theta_1+\theta_2+\theta_3)$.
We shift the integration variable by $\DZ$. After the shift the
spectral angles are those of Eq.~\eqref{eq:saddleR}, which do not
depend on the Zeeman field explicitly, and the distribution function
becomes $\tanh[(\epsilon-\DZ)/2T]$. The part of this function that is
odd in $\epsilon$ gives no contribution because of the particle-hole
symmetry of the spectral functions. This is the manifestation of the
symmetry \eqref{eq:U} in the kernel. The even part is $-\Phi(\epsilon)$
with
\begin{align}
\Phi(\epsilon)&=\frac12\Big[\tanh\frac{\epsilon+\DZ}{2T}-\tanh\frac{\epsilon-\DZ}{2T}\Big]\nonumber\\
&=\frac{\sinh(\DZ/T)}{\cosh(\epsilon/T)+\cosh(\DZ/T)} .
\label{eq:Phi}
\end{align}
The function $\Phi(\epsilon)$ is the difference of the equilibrium
occupation numbers of the quasiparticles with opposite spin
projections.

Summation over the two channels with the help of Eq.~\eqref{eq:T3sum}
gives the central result of this paper,
\begin{equation}
j_i(t)=\cA\,t_{ijk}\!\sum_{\omega_1,\omega_2}\!A_j(\omega_1)A_k(\omega_2)\,\cK(\omega_1,\omega_2)\,e^{-i(\omega_1+\omega_2)t},
\label{eq:jfinal}
\end{equation}
\begin{equation}
\cA=576\pi\,e^3\nu\,\lambda\mu\DSO\,\tau^2\,T_{c0}.
\label{eq:calA}
\end{equation}
The dimensionless kernel is
\begin{align}
\cK(\omega_1,\omega_2)={}&\frac{1}{8\pi T_{c0}}\int_0^\infty\!d\epsilon\,\Phi(\epsilon)\,{\rm Re}\cosh\theta^R_\epsilon\nonumber\\
&-\frac{1}{32\pi T_{c0}}\int_{-\infty}^{\infty}\!d\epsilon\,\Big\{
\Phi(\epsilon_3)\big[C_{RRR}-C_{RRA}\big]\nonumber\\
&+\Phi(\epsilon_2)\big[C_{RRA}-C_{RAA}\big]\nonumber\\
&+\Phi(\epsilon_1)\big[C_{RAA}-C_{AAA}\big]\Big\}_{\rm sym},
\label{eq:K}
\end{align}
where $\epsilon_1=\epsilon$, $\epsilon_2=\epsilon-\omega_1$,
$\epsilon_3=\epsilon-\omega_1-\omega_2$,
\begin{equation}
C_{abc}=\cosh\big(\theta^a_{\epsilon_1}+\theta^b_{\epsilon_2}+\theta^c_{\epsilon_3}\big),
\label{eq:Cabc}
\end{equation}
and the subscript ``sym'' denotes the symmetrization in $\omega_1$ and
$\omega_2$. Each square bracket in Eq.~\eqref{eq:K} contains the
spectral function of the state whose occupation factor multiplies it.
The integrand is therefore the response of a thermally excited
quasiparticle. The product $\nu\mu$ in Eq.~\eqref{eq:calA} equals $n/4$,
where $n$ is the total electron density.

The kernel has the following general properties. (i) In the normal
state $C_{RRR}=-C_{RRA}=C_{RAA}=-C_{AAA}=1$ and
${\rm Re}\cosh\theta^R=1$, so that $\cK=0$. The second-order current of
the model exists only in the superconducting state. (ii) At $T\to0$
the function $\Phi(\epsilon)$ tends to the step function
$\theta(\DZ-|\epsilon|)$. For $\DZ<\epsilon_g$ this interval lies
inside the gap, and $\cK\to0$. The reason is that the ground state has
zero total spin projection, as do all states that are connected to it
by the perturbation. The energies of these states do not depend on
$\DZ$. The response is carried by thermally excited quasiparticles.
(iii) In a weak field, $\DZ\ll T$, one has
$\Phi(\epsilon)\simeq\DZ F'(\epsilon)$ with
$F'(\epsilon)=(2T)^{-1}\cosh^{-2}(\epsilon/2T)$, and the kernel is
linear in the field,
\begin{equation}
\cK(\omega_1,\omega_2)\simeq\frac{\DZ}{T_{c0}}\,S(\omega_1,\omega_2).
\label{eq:Klin}
\end{equation}
The function $S$ is given by Eq.~\eqref{eq:K} with the replacement
$\Phi\to T_{c0}F'$. (iv) At low temperatures, $\epsilon_g-\DZ\gg T$,
the occupation factor in the relevant range of energies is
$\Phi(\epsilon)\simeq T\sinh(\DZ/T)F'(\epsilon)$, and
\begin{equation}
\cK(\omega_1,\omega_2)\simeq\frac{T}{T_{c0}}\sinh\frac{\DZ}{T}\;S(\omega_1,\omega_2)\Big|_{\Delta=\Delta(T,\DZ)} .
\label{eq:factor}
\end{equation}
(v) The kernel does not contain the diffusion coefficient. The
dependence of the current on disorder is contained in the factor
$\tau^2$ of Eq.~\eqref{eq:calA}. (vi) The kernel
$\cK(\omega,-\omega)$ is real and even in $\omega$.

For a monochromatic field $\E(t)={\rm Re}[\bm{\mathcal E}e^{-i\omega t}]$
we have $\A_\omega=\bm{\mathcal E}/2i\omega$. Equation~\eqref{eq:jfinal}
then gives the rectified current and the current at the doubled
frequency,
\begin{align}
\jj_{\rm dc}&=\frac{\cA}{2\omega^2}\,\cK_{\rm PGE}(\omega)\,\bm{\mathcal F},\label{eq:jdc}\\
j_i^{(2\omega)}(t)&=-\frac{\cA}{2\omega^2}\,{\rm Re}\big[\cK_{\rm SHG}(\omega)\,t_{ijk}\mathcal E_j\mathcal E_k\,e^{-2i\omega t}\big],\label{eq:jshg}
\end{align}
where $\cK_{\rm PGE}(\omega)=\cK(\omega,-\omega)$,
$\cK_{\rm SHG}(\omega)=\cK(\omega,\omega)$, and
\begin{equation}
\mathcal F_i=t_{ijk}{\rm Re}(\mathcal E_j\mathcal E_k^*)
=\big(|\mathcal E_x|^2-|\mathcal E_y|^2,\,-2{\rm Re}\,\mathcal E_x\mathcal E_y^*\big).
\end{equation}
In agreement with the symmetry analysis of Sec.~\ref{sec:model}, the
rectified current is determined by the linear polarization of the
light. For light polarized at the angle $\varphi$ to the $x$ axis the
current is directed along the line at the angle $-2\varphi$, and its
sign is determined by the sign of $\cK_{\rm PGE}$.

\subsection{Nonreciprocal superfluid density}\label{sec:static}

\begin{figure*}[t]
\centering
\includegraphics[width=0.98\textwidth]{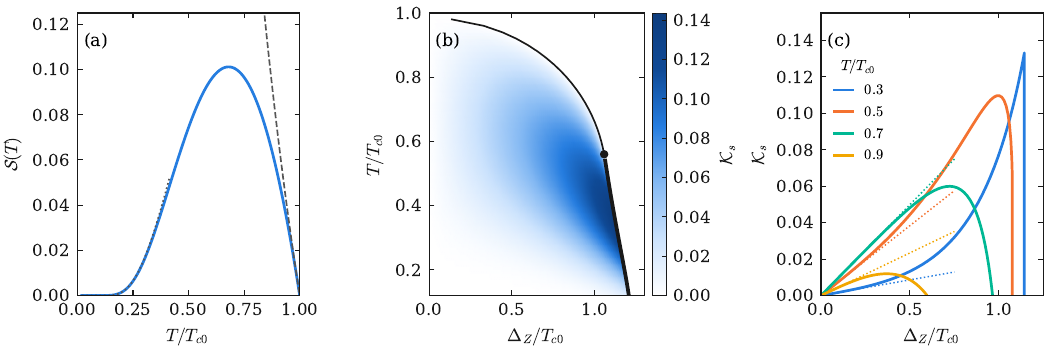}
\caption{Nonreciprocal superfluid density. (a) Function $\cS(T)$ of
Eq.~\eqref{eq:Sstat}, which determines the response linear in the
Zeeman field. The dashed and dotted lines are the asymptotes of
Eq.~\eqref{eq:Slimits}. (b) Static kernel $\cK_s$ in the
superconducting region of the phase diagram. The lines have the same
meaning as in Fig.~\ref{fig:phase}(a). (c) Static kernel as a function
of the Zeeman energy at several temperatures. The dotted lines show the
linear dependence \eqref{eq:Klin}. In panels (b) and (c)
$\Gamma=0.02\,T_{c0}$.}
\label{fig:static}
\end{figure*}

We begin the analysis with the static limit. For a time-independent
vector potential Eq.~\eqref{eq:jfinal} determines the term in the
supercurrent that is quadratic in the gauge-invariant condensate
momentum,
\begin{equation}
j_i=-Q_sA_i+\cA\,\cK_s\,t_{ijk}A_jA_k,\qquad \cK_s\equiv\cK(0,0).
\label{eq:jstatic}
\end{equation}
Here $Q_s=4\pi\sigma_NT\sum_{n\ge0}{\rm Re}\sin^2\theta_n$ is the
superfluid stiffness, which equals
$\pi\sigma_N\Delta\tanh(\Delta/2T)$ for $\DZ=0$ and $\Gamma=0$.
Following Ref.~\cite{Watanabe2022}, we refer to the coefficient
$\cA\cK_s$ as the nonreciprocal superfluid density. For a vector
potential of magnitude $A$ directed at the angle $\varphi$ to the $x$
axis, the second term in Eq.~\eqref{eq:jstatic} has the component
$\cA\cK_sA^2\cos3\varphi$ along $\A$ and the component
$-\cA\cK_sA^2\sin3\varphi$ in the perpendicular direction. The
supercurrent thus depends on the sign of the condensate momentum, with
the threefold angular dependence dictated by the symmetry.

In the static limit the retarded and advanced contributions to
Eq.~\eqref{eq:K} combine into a sum over the Matsubara frequencies,
\begin{equation}
\cK_s=-\frac{T}{T_{c0}}\sum_{n\ge0}{\rm Im}\big[\cos\theta_n\sin^2\theta_n\big],
\label{eq:Ks}
\end{equation}
with $\theta_n$ from Eq.~\eqref{eq:saddleM}. For $\Gamma=0$ this
expression is
\begin{equation}
\cK_s=-\frac{T}{T_{c0}}\sum_{n\ge0}{\rm Im}\,\frac{(\epsilon_n+i\DZ)\,\Delta^2}{\big[(\epsilon_n+i\DZ)^2+\Delta^2\big]^{3/2}} .
\label{eq:KsBCS}
\end{equation}
In a weak field $\cK_s=(\DZ/T_{c0})\,\cS(T)$ with
\begin{align}
\cS(T)&=T\sum_{n\ge0}\frac{\Delta^2(2\epsilon_n^2-\Delta^2)}{(\epsilon_n^2+\Delta^2)^{5/2}}\nonumber\\
&=\frac{\Delta^2}{\pi T^2}\sum_{k\ge1}(-1)^{k+1}k^2K_0\Big(\frac{k\Delta}{T}\Big),
\label{eq:Sstat}
\end{align}
where $K_0$ is the modified Bessel function. The limiting forms are
\begin{equation}
\cS\simeq
\begin{cases}
\dfrac{7\zeta(3)}{4\pi^3}\dfrac{\Delta^2}{T^2}, & T\to T_{c0},\\[10pt]
\dfrac{1}{\sqrt{2\pi}}\Big(\dfrac{\Delta}{T}\Big)^{3/2}e^{-\Delta/T}, & T\ll\Delta .
\end{cases}
\label{eq:Slimits}
\end{equation}
The function $\cS(T)$ is shown in Fig.~\ref{fig:static}(a). It vanishes
linearly at the transition, is exponentially small at low temperatures,
and has a maximum $\cS\simeq0.10$ at $T\simeq0.68\,T_{c0}$. Near the
transition the second term of Eq.~\eqref{eq:jstatic} has the form of
the current that follows from a Ginzburg-Landau functional with a
gradient term of the third order~\cite{Wakatsuki2017,deMiranda2026PRB}.

The dependence of $\cK_s$ on the Zeeman field in the whole phase
diagram is shown in Figs.~\ref{fig:static}(b) and \ref{fig:static}(c).
Two regimes can be distinguished. Below the tricritical temperature
Eq.~\eqref{eq:factor} applies in almost the whole range of fields. The
response is activated,
$\cK_s\propto\exp[-(\Delta-\DZ)/T]$, and the Zeeman field lowers the
activation energy. The order parameter in this regime depends on the
field only weakly. The kernel therefore grows exponentially with $\DZ$
up to the first-order transition, where it drops to zero
discontinuously. At $T=0.3\,T_{c0}$ the value at the transition exceeds
the extrapolation of the linear dependence by almost an order of
magnitude. The largest value in the phase diagram, $\cK_s\simeq0.14$,
is reached on the first-order line at $T\simeq0.36\,T_{c0}$. Above the
tricritical temperature the dependence is nonmonotonic. The kernel is
linear in $\DZ$ in weak fields, passes through a maximum, and vanishes
continuously at the second-order line together with the order
parameter.

The static term of the current is related to the spin density by
thermodynamics. Let $F$ be the free energy density of the state with a
given condensate momentum, and let $N_\sigma$ be the density of
electrons with the spin projection $\sigma$. Then
$j_i=-\partial F/\partial A_i$ and
$N_\uparrow-N_\downarrow=-\partial F/\partial\DZ$, so that
$\partial(N_\uparrow-N_\downarrow)/\partial A_i=\partial j_i/\partial\DZ$.
The second term of Eq.~\eqref{eq:jstatic} therefore corresponds to a
spin density that is cubic in the condensate momentum,
\begin{equation}
\delta(N_\uparrow-N_\downarrow)=\frac{\cA}{3}\,\frac{\partial\cK_s}{\partial\DZ}\,t_{ijk}A_iA_jA_k .
\label{eq:spin}
\end{equation}
The derivative is taken along the equilibrium dependence of the order
parameter on the field. Since $\cK_s$ is odd in $\DZ$, the spin density
\eqref{eq:spin} is even in $\DZ$ and remains finite in zero field. In
this case $\partial\cK_s/\partial\DZ=\cS(T)/T_{c0}$, and for the
condensate momentum directed at the angle $\varphi$ to the $x$ axis
\begin{equation}
N_\uparrow-N_\downarrow=192\pi\,\nu\lambda\mu\DSO\tau^2\,\cS(T)\,(eA)^3\cos3\varphi .
\label{eq:spin0}
\end{equation}
A supercurrent thus polarizes the spins along the normal to the layer
in the absence of a magnetic field. The polarization changes sign
together with the current and has the same threefold angular dependence
as the nonreciprocal part of the supercurrent. Its temperature
dependence is given by the function $\cS(T)$ of
Fig.~\ref{fig:static}(a), so that the effect is due to thermally
excited quasiparticles. The numerical solution of the static
Eilenberger equation of Appendix~\ref{app:eil}, in which the spin
density is found directly from the Green's function, confirms the
relation between Eqs.~\eqref{eq:jstatic} and \eqref{eq:spin} and the
dependence on the magnitude and direction of the condensate momentum.
The first term of Eq.~\eqref{eq:jstatic}
gives in the same way the contribution
$-(A^2/2)\,\partial Q_s/\partial\DZ$, which is even in the condensate
momentum and vanishes in zero field.

Equations \eqref{eq:spin} and \eqref{eq:spin0} describe the state of
thermodynamic equilibrium. The model conserves the spin projection. The
equilibrium spin density is therefore established by processes that are
not included in the model, namely by spin relaxation or by the
diffusion of spin from the parts of the sample that carry no
supercurrent. If the condensate momentum changes faster than the spin
relaxes, the spin density does not follow it. The supercurrent then
produces a difference of the chemical potentials of the two spin
projections, which compensates the change of the equilibrium spin
density. This difference is of the second or higher order in the
condensate momentum. It changes the current in the third order and does
not affect the results for the second-order current.

A spin polarization induced by a supercurrent is known as the
magnetoelectric effect~\cite{Edelstein1995}. In polar and other
gyrotropic superconductors it is linear in the
supercurrent~\cite{Edelstein1995,Virtanen2022}. In superconductors with
altermagnetic order it is quadratic~\cite{Heras2026}. The point group
$D_{3h}$ is not gyrotropic, and the linear effect is absent. The spin
density is odd under time reversal, whereas a quadratic form of the
condensate momentum is even. A quadratic effect is therefore not
allowed in zero field. The cubic term \eqref{eq:spin0} is then the
leading magnetoelectric effect of the model in zero field.

Both $\cK_{\rm PGE}(\omega)$ and $\cK_{\rm SHG}(\omega)$ tend to
$\cK_s$ at $\omega\to0$. According to Eqs.~\eqref{eq:jdc} and
\eqref{eq:jshg}, the second-order conductivities then diverge as
$\omega^{-2}$. The same behavior was found in clean
superconductors~\cite{Watanabe2022}. It reflects the fact that the
static response is determined by the vector potential.

\subsection{Photogalvanic effect}\label{sec:pge}

\begin{figure*}[t]
\centering
\includegraphics[width=0.9\textwidth]{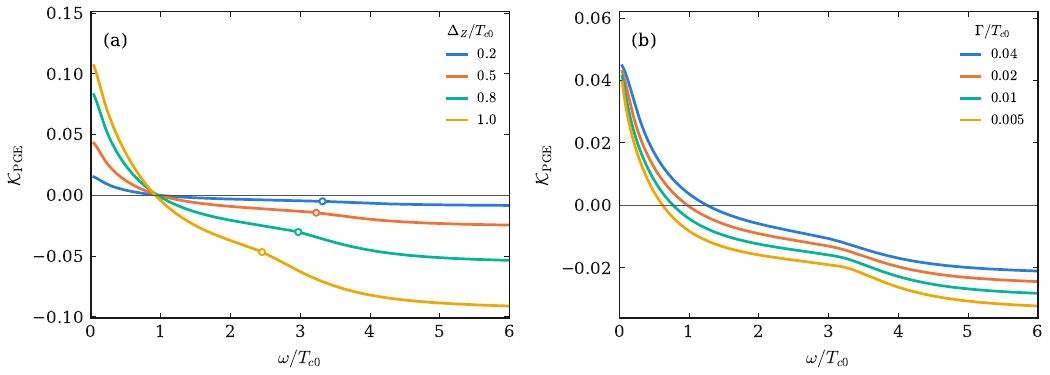}
\caption{Kernel of the rectified current, Eq.~\eqref{eq:jdc}, as a
function of frequency at $T=0.5\,T_{c0}$. (a) Several values of the
Zeeman energy at $\Gamma=0.02\,T_{c0}$. The open circles mark the
threshold $\omega=2\Delta(T,\DZ)$. (b) Several values of the depairing
rate at $\DZ=0.5\,T_{c0}$.}
\label{fig:pgefreq}
\end{figure*}

The rectified current is given by Eq.~\eqref{eq:jdc}. We first discuss
the singularity of the kernel $\cK_{\rm PGE}(\omega)$, which is specific
to the rectified response, and then its dependence on the frequency and
on the Zeeman field.

\subsubsection{Logarithmic singularity}

For $\omega_1+\omega_2=0$ the energies $\epsilon_1$ and $\epsilon_3$ in
Eq.~\eqref{eq:K} coincide. The terms $C_{RRA}$ and $C_{RAA}$ then
contain the product of a retarded and an advanced function at the same
energy. For the BCS spectral angle
\begin{equation}
\cosh\theta^R_\epsilon\cosh\theta^A_\epsilon+\sinh\theta^R_\epsilon\sinh\theta^A_\epsilon
=-\frac{\epsilon^2+\Delta^2}{|\epsilon^2-\Delta^2|} ,
\end{equation}
which is the square of the singularity of the BCS density of states.
The integral over the energy diverges logarithmically at
$\epsilon=\pm\Delta$. If the gap edge has a small width $\gamma$, the
kernel has the form
\begin{equation}
\cK_{\rm PGE}(\omega)=-\cL(\omega)\,\ln\frac{\Delta}{\gamma}+\cK_{\rm reg}(\omega),
\label{eq:Klog}
\end{equation}
with the coefficient
\begin{align}
\cL(\omega)={}&\frac{\Delta}{8\pi T_{c0}}\bigg\{\big[\Phi(\Delta)-\Phi(\Delta+\omega)\big]\sqrt{\frac{\omega+2\Delta}{\omega}}\nonumber\\
&+\theta(\omega-2\Delta)\big[\Phi(\Delta)-\Phi(\omega-\Delta)\big]\sqrt{\frac{\omega-2\Delta}{\omega}}\bigg\}.
\label{eq:L}
\end{align}
The first term describes a quasiparticle at the gap edge that absorbs a
photon. The second term exists above the threshold $\omega=2\Delta$ and
describes the transitions between the two gap edges. The coefficient
$\cL$ is positive. It does not depend on the mechanism that rounds the
gap edge, whereas the regular part $\cK_{\rm reg}$ does. For the
depairing model \eqref{eq:saddleR} the width of the edge is
proportional to $\Gamma^{2/3}\Delta^{1/3}$, so that
$\ln(\Delta/\gamma)$ is replaced by $\tfrac23\ln(\Delta/\Gamma)$. The
Zeeman field does not regularize the logarithm, because the two
functions in the singular product belong to the same channel and are
shifted by the same energy.

In a weak field $\cL=(\DZ/T_{c0})\cL_1$, and the limiting forms of
$\cL_1$ are
\begin{equation}
\cL_1\simeq
\begin{cases}
\dfrac{\Delta}{8\pi}\,|F''(\Delta)|\sqrt{2\Delta\omega}, & \omega\ll\Delta,T,\\[10pt]
\dfrac{\Delta}{8\pi T}\cosh^{-2}\dfrac{\Delta}{2T}, & \omega\gg\Delta,T,\\[10pt]
\dfrac{\Delta}{8\pi T}\tanh^2\dfrac{\omega}{2T}, & \Delta\ll\omega,T .
\end{cases}
\label{eq:Llimits}
\end{equation}
The last line applies near the transition temperature. In this region
the logarithmic term is of the order of $\Delta/T$ for $\omega\gtrsim T$. It
is larger than the static value, which is proportional to
$\Delta^2/T^2$ according to Eq.~\eqref{eq:Slimits}, and has the
opposite sign. A logarithm of the same origin is known in the linear
absorption of a superconductor at low
frequencies~\cite{Mattis1958}.

\subsubsection{Dependence on frequency}

Figure~\ref{fig:pgefreq}(a) shows the kernel as a function of
frequency. At $\omega\to0$ it tends to the positive static value
$\cK_s$. With increasing frequency the kernel decreases, changes sign
at a frequency $\omega_0$ of the order of $T_{c0}$, and saturates at a
negative value. In the limit $\omega\gg\Delta,T$ the intermediate state
in Eq.~\eqref{eq:K} is at a high energy, where the spectral functions
have their normal-state values, and for $\Gamma\to0$
\begin{equation}
\cK_{\rm PGE}=-\frac{1}{4\pi T_{c0}}\!\int_\Delta^\infty\!\!d\epsilon\,\Phi(\epsilon)
\bigg[\frac{\epsilon^2+\Delta^2}{\epsilon^2-\Delta^2}-\frac{\epsilon}{\sqrt{\epsilon^2-\Delta^2}}\bigg],
\label{eq:plateau}
\end{equation}
where the divergence at the lower limit is cut off as in
Eq.~\eqref{eq:Klog}. The rectified current at a fixed amplitude of the
electric field therefore varies as $\omega^{-2}$ both at low and at
high frequencies, with coefficients of opposite signs.

The threshold $\omega=2\Delta$ appears in Fig.~\ref{fig:pgefreq}(a)
only as a change of the slope, which is due to the second term in
Eq.~\eqref{eq:L}. There is no resonance at this frequency. The reason
is that the response is carried by the quasiparticles that are already
present in equilibrium. The breaking of Cooper pairs by the field does
not contribute to the second-order current, in accordance with property
(ii) of Sec.~\ref{sec:current}.

The dependence on the depairing rate is shown in
Fig.~\ref{fig:pgefreq}(b). The static value is not sensitive to
$\Gamma$. At finite frequency a decrease of $\Gamma$ shifts the kernel
downward, in agreement with Eq.~\eqref{eq:Klog}. As a result, the
frequency $\omega_0$ of the sign change decreases, and the magnitude of
the negative plateau increases. The position of the sign change thus
depends on the depairing mechanism.

\subsubsection{Dependence on the Zeeman field}

\begin{figure*}[t]
\centering
\includegraphics[width=0.9\textwidth]{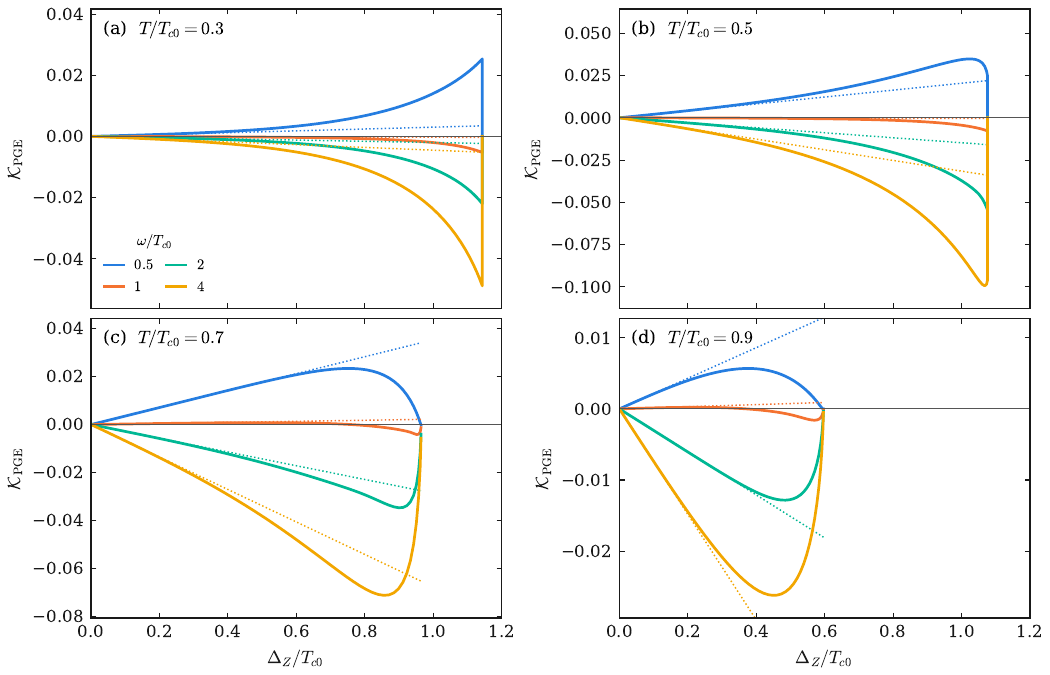}
\caption{Kernel of the rectified current as a function of the Zeeman
energy at four temperatures and several frequencies. The order
parameter is determined self-consistently. The dotted lines show the
linear dependence \eqref{eq:Klin}. In panels (a) and (b) the transition
to the normal state is of the first order, and in panels (c) and (d)
it is of the second order. $\Gamma=0.02\,T_{c0}$.}
\label{fig:pgefield}
\end{figure*}

\begin{figure*}[t]
\centering
\includegraphics[width=0.98\textwidth]{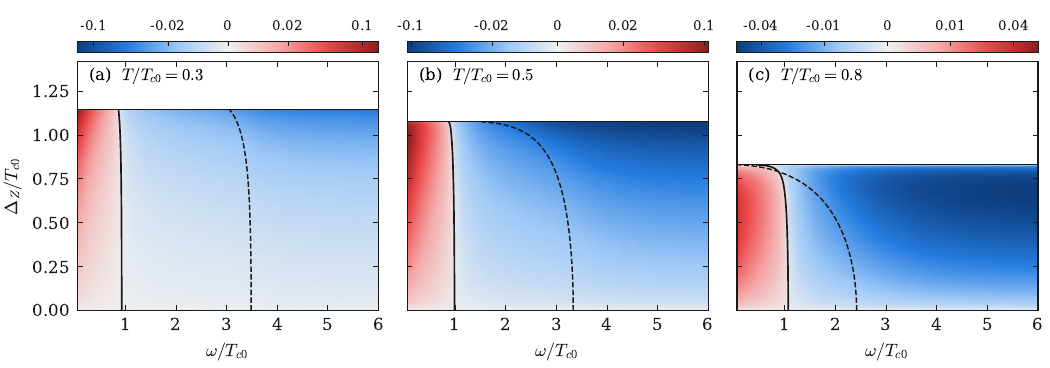}
\caption{Kernel of the rectified current $\cK_{\rm PGE}$ in the plane
of frequency and Zeeman energy at three temperatures. The color scale
is proportional to the square root of the magnitude and is chosen
separately for each panel. Solid line: $\cK_{\rm PGE}=0$. Dashed line:
threshold $\omega=2\Delta(T,\DZ)$. Horizontal line: transition to the
normal state. $\Gamma=0.02\,T_{c0}$.}
\label{fig:maps}
\end{figure*}

The dependence of the kernel on the Zeeman energy at fixed frequency is
shown in Fig.~\ref{fig:pgefield}, and the full dependence on both
variables in Fig.~\ref{fig:maps}. The two regimes identified for the
static response are present at all frequencies. Below the tricritical
temperature [Figs.~\ref{fig:pgefield}(a) and \ref{fig:pgefield}(b)]
the kernel follows Eq.~\eqref{eq:factor}. Its magnitude grows
exponentially with $\DZ$ and exceeds the linear extrapolation by a
large factor near the first-order transition, where the response
vanishes discontinuously. Above the tricritical temperature
[Figs.~\ref{fig:pgefield}(c) and \ref{fig:pgefield}(d)] the dependence
is linear in weak fields and nonmonotonic in stronger fields. The
magnitude of the kernel has a maximum at a field in the range from
$0.6$ to $0.9$ of the critical one, depending on temperature and
frequency. At larger fields the response decreases and vanishes
continuously at the second-order transition.

The frequency of the sign change depends on the Zeeman field only
weakly, except in the vicinity of the second-order transition
(Fig.~\ref{fig:maps}). The rectified current at a given frequency
therefore keeps its sign in the whole range of fields in most of the
phase diagram. The dependence of the kernel on the field at fixed
frequency retains its form when the depairing rate is changed.

\subsection{Second-harmonic generation}\label{sec:shg}

\begin{figure*}[t]
\centering
\includegraphics[width=0.98\textwidth]{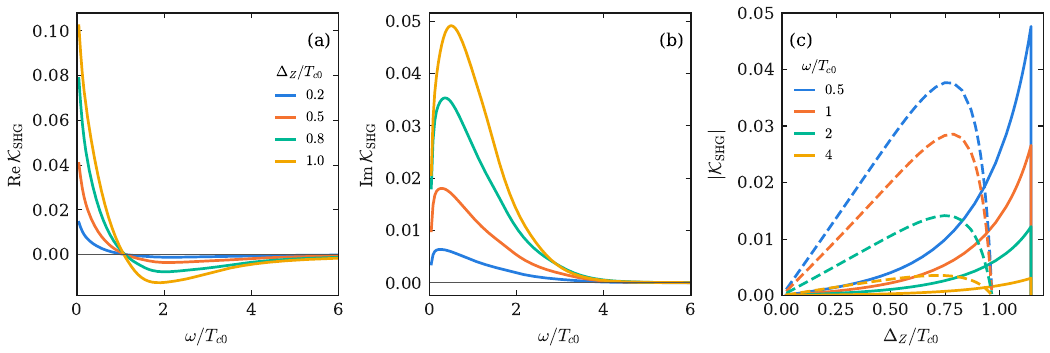}
\caption{Kernel of the second harmonic, Eq.~\eqref{eq:jshg}. (a) Real
part and (b) imaginary part as functions of frequency at
$T=0.5\,T_{c0}$ for several values of the Zeeman energy. (c) Magnitude
as a function of the Zeeman energy at $T=0.3\,T_{c0}$ (solid lines) and
$T=0.7\,T_{c0}$ (dashed lines) for several frequencies.
$\Gamma=0.02\,T_{c0}$.}
\label{fig:shg}
\end{figure*}

The current at the doubled frequency is given by Eq.~\eqref{eq:jshg}
with the complex kernel $\cK_{\rm SHG}(\omega)=\cK(\omega,\omega)$,
which is shown in Fig.~\ref{fig:shg}. The real part starts from the
static value $\cK_s$, changes sign at a frequency of the order of
$T_{c0}$, and decays at high frequencies. The imaginary part vanishes
at $\omega\to0$, has a maximum at a frequency below $T_{c0}$, and also
decays at high frequencies. In contrast to the rectified current, the
second harmonic has no logarithmic singularity, because the energies
$\epsilon_1$ and $\epsilon_3$ in Eq.~\eqref{eq:K} differ by $2\omega$.
For this reason $\cK_{\rm SHG}$ is not sensitive to the depairing rate.

The kernel has no resonances at $\omega=\Delta$ and at
$\omega=2\Delta$. This property distinguishes the second harmonic from
the third harmonic of a centrosymmetric superconductor, which contains
the resonance of the amplitude mode at
$\omega=\Delta$~\cite{Matsunaga2014,Shimano2020,Silaev2019,Derendorf2024}.
As explained in Sec.~\ref{sec:current}, the amplitude mode is excited
in the second order in the field and does not contribute to the
second-order current. It enters the second harmonic and the rectified
current in the fourth order.

The dependence of the second harmonic on the Zeeman field
[Fig.~\ref{fig:shg}(c)] is similar to that of the static kernel. It is
activated and ends with a jump at the first-order transition at low
temperatures, and it is nonmonotonic above the tricritical temperature.

The current \eqref{eq:jshg} is the source of the radiation at the
frequency $2\omega$. For a film in vacuum the amplitude of the emitted
field is $-(Z_0/2)\,j^{(2\omega)}/[1+Z_0\sigma(2\omega)/2]$, where $Z_0$
is the impedance of vacuum and $\sigma(2\omega)$ is the linear sheet
conductivity of the film. The denominator describes the screening of
the nonlinear current by the linear response.

\subsection{Depairing by the driving field}\label{sec:gammaA}

The depairing rate $\Gamma$ was introduced in Sec.~\ref{sec:eq} as a
parameter. We now show that the action \eqref{eq:action} contains a
mechanism that rounds the gap edge. It is the effect of the driving
field on the spectral functions, which is described by the first term
of the action and appears in the same order in the field as the
rectified current.

In the second order in the field the Usadel equation
\eqref{eq:Usadel} has the source discussed in Sec.~\ref{sec:current}.
We keep the part of the equation that is diagonal in the energy, which
determines the time-averaged spectral functions. Using
$[A_i\hat\tau_3,\check Q[A_i\hat\tau_3,\check Q]]_{\epsilon\epsilon}
=|\A_\omega|^2\sum_\pm[\tilde Q_{\epsilon\pm\omega},Q_\epsilon]$, we
obtain
\begin{equation}
\Big[\check H_\epsilon+i\alpha\sum_{\pm}\tilde Q_{\epsilon\pm\omega}\,,\,Q_\epsilon\Big]=0,\qquad
\alpha=\frac{De^2|\bm{\mathcal E}|^2}{4\omega^2}.
\label{eq:floquet}
\end{equation}
In the limit $\omega\to0$ this is the equation for a superconductor
with a static superflow, and it has the form of
Eq.~\eqref{eq:saddleR} with $\Gamma=4\alpha$~\cite{Maki1969}. At finite
frequency the equation describes the spectral functions dressed by the
absorption and emission of
photons~\cite{Semenov2016}. To the first order in $\alpha$ the solution
has the BCS form with the replacements
\begin{equation}
\epsilon\to\epsilon+i\alpha\sum_\pm\cosh\theta^R_{\epsilon\pm\omega},\qquad
\Delta\to\Delta-i\alpha\sum_\pm\sinh\theta^R_{\epsilon\pm\omega}.
\end{equation}
Near the gap edge this gives
$\epsilon^2-\Delta^2\to\epsilon^2-\Delta^2+2i\Delta\gamma_A$ with
\begin{equation}
\gamma_A=\frac{\bar De^2|\bm{\mathcal E}|^2}{4\omega^2}\bigg[\sqrt{\frac{\omega+2\Delta}{\omega}}+\theta(\omega-2\Delta)\sqrt{\frac{\omega-2\Delta}{\omega}}\bigg],
\label{eq:gammaA}
\end{equation}
where $\bar D=(D_++D_-)/2$. The square brackets contain the same
factors as Eq.~\eqref{eq:L}. The quantity $\gamma_A$ is the rate at
which a quasiparticle at the gap edge absorbs a photon. If no other
depairing mechanism is present, Eq.~\eqref{eq:Klog} gives
\begin{equation}
\jj_{\rm dc}=\frac{\cA}{2\omega^2}\,\bm{\mathcal F}\,\Big[\cK_{\rm reg}(\omega)-\cL(\omega)\ln\frac{\Delta}{\gamma_A}\Big].
\label{eq:jlog}
\end{equation}
The rectified current is then proportional to
$|\bm{\mathcal E}|^2\ln(1/|\bm{\mathcal E}|^2)$. Equation~\eqref{eq:jlog}
has logarithmic accuracy. The coefficient $\cL$ is exact, whereas the
argument of the logarithm is determined up to a numerical factor,
because the expansion in the field is not valid at energies closer to
the gap edge than $\gamma_A$.

In practice the logarithm is cut off by the largest of several rates.
These are the rate $\gamma_A$, the depairing rate due to other sources,
the inelastic relaxation rate of quasiparticles, and the modulation
frequency of the radiation. If the intensity is modulated at a
frequency $\Omega$, the kernel $\cK(\omega,-\omega+\Omega)$ contains
$\ln[\Delta/(-i\Omega)]$ instead of $\ln(\Delta/\gamma)$. Accordingly,
after the radiation is switched on, the rectified current varies
logarithmically in time until the time $1/\gamma$.

The use of the equilibrium saddle point with a fixed depairing rate
$\Gamma$ in Secs.~\ref{sec:static}--\ref{sec:shg} requires
$\gamma_A\ll\Gamma$. Two more conditions follow from the terms of the
fourth order in the field. First, the correction $\check Q^{(2)}$
contains the nonequilibrium distribution of quasiparticles, which is of
the order of $\alpha\tau_{\rm in}$, where $\tau_{\rm in}$ is the
inelastic relaxation time~\cite{Eliashberg1970}. The corresponding
correction to the rectified current is small if
$\alpha\tau_{\rm in}\ll1$. At low temperatures and for
$\omega>2\Delta$ the condition is stronger. The second-order response
is proportional to the exponentially small number of thermal
quasiparticles, whereas the quasiparticles created by the field are not
restricted by this factor. The second-order result then requires
$\alpha\tau_{\rm in}\ll\exp[-(\Delta-\DZ)/T]$. Second, the resonance of
the amplitude mode enters the rectified current and the second
harmonic with the relative weight $\alpha/\Delta$.

\section{Discussion}\label{sec:disc}

\subsection{Magnitude of the effect}

We estimate the rectified current for gated MoS$_2$. We use the
parameters of Refs.~\cite{Wakatsuki2017,Saito2016}, namely the electron
density $n=1.2\times10^{14}$~cm$^{-2}$, the mass $m=0.5\,m_e$, the
transition temperature $T_{c0}=8.8$~K, the Ising splitting
$\DSO=7.5$~meV, and the warping parameter $2m|\lambda|=0.49$~\AA. The
sheet resistance of $140~\Omega$ corresponds to the scattering rate
$1/\tau=6.2$~meV. Then $\mu=287$~meV, $T_{c0}\tau\approx0.12$, and
$\DSO\tau\approx1.2$. It is convenient to write Eq.~\eqref{eq:jdc} as
$\jj_{\rm dc}=j_A\,\cK_{\rm PGE}\,\bm{\mathcal F}/|\bm{\mathcal E}|^2$ with
the scale
\begin{equation}
j_A=\frac{\cA|\bm{\mathcal E}|^2}{2\omega^2}=72\pi\,\frac{en|\lambda|}{\hbar}\Big(\frac{e\mathcal E}{\hbar\omega}\Big)^2\frac{\DSO T_{c0}\tau^2}{\hbar^2},
\label{eq:jA}
\end{equation}
where we restored $\hbar$. For the field amplitude
$\mathcal E=1$~V/cm inside the film and the frequency
$\omega/2\pi=0.3$~THz, which corresponds to $\omega=1.6\,T_{c0}$, we
obtain $j_A\approx2\times10^{-4}$~A/m. At $T=0.5\,T_{c0}$ the kernel at
this frequency is $\cK_{\rm PGE}\approx-0.007$ for $\DZ=0.5\,T_{c0}$
and $\cK_{\rm PGE}\approx-0.03$ for $\DZ=T_{c0}$
[Fig.~\ref{fig:pgefreq}(a)]. The rectified current is then of the order
of $10^{-6}$ to $10^{-5}$~A/m. For comparison, the amplitude of the
linear current in the normal state at the same field is
$\sigma_N\mathcal E\approx0.7$~A/m. The scale $j_A$ grows as
$\omega^{-2}$ with decreasing frequency, and at $0.1$~THz it is an
order of magnitude larger. The ratio of the rectified current to the
linear current is proportional to the field amplitude. The conditions
of Sec.~\ref{sec:gammaA} limit the field amplitude from above. For the
parameters used here $\alpha/T_{c0}\sim10^{-5}$ at
$\mathcal E=1$~V/cm and $0.3$~THz, and these conditions are satisfied.
At fields of tens of V/cm the corrections of the fourth order have to
be taken into account.

The field $\bm{\mathcal E}$ in Eqs.~\eqref{eq:jdc} and \eqref{eq:jA}
is the field inside the film. For a film in vacuum at normal incidence
it is related to the field of the incident wave as
$\bm{\mathcal E}=\bm{\mathcal E}_{\rm in}/[1+Z_0\sigma(\omega)/2]$, in
the notation of Sec.~\ref{sec:shg}. Below the threshold $\omega=2\Delta$
the conductivity is dominated by the response of the condensate,
$\sigma\simeq iQ_s/\omega$. Then
\begin{equation}
\jj_{\rm dc}=\frac{\cA}{2}\,\frac{\cK_{\rm PGE}(\omega)}{\omega^2+\omega_s^2}\,\bm{\mathcal F}_{\rm in},\qquad \omega_s=\frac{Z_0Q_s}{2},
\label{eq:jscreen}
\end{equation}
where $\bm{\mathcal F}_{\rm in}$ is constructed from the incident field.
At $\omega\ll\omega_s$ the film reflects the wave and carries the
screening current, whose amplitude does not depend on the frequency.
The amplitude of the condensate momentum is then also independent of
the frequency. At a fixed incident field the rectified current
therefore does not grow as $\omega^{-2}$ and tends to a constant at
$\omega\to0$. For the parameters given above $\omega_s$ is about
$4\Delta$ at low temperatures, so that this regime occupies the whole
range of frequencies below the threshold. At $0.3$~THz the field inside
the film is smaller than the incident field by a factor of about four.

The nonreciprocal part of the supercurrent in Eq.~\eqref{eq:jstatic}
can be compared with its linear part at the condensate momentum of the
order of the inverse coherence length $\xi$. The ratio is of the order
of $144\,(m\lambda/\xi)(\DSO\tau)(\DZ/\Delta)\,\cS$. For the parameters
listed above and $\xi\approx8$~nm~\cite{Saito2016} it is of the order of
$10^{-3}$ for a Zeeman energy that corresponds to a magnetic field of
one tesla.

\subsection{Detection of the rectified current}

The kernel $\cK_{\rm PGE}$ determines the current at a given
time-dependent vector potential that has no static part. In a
superconductor the static part of the gauge-invariant vector potential
is the condensate momentum, which is fixed by the external circuit. The
total direct current is $\jj_{\rm dc}-Q_s\A_{\rm dc}$. A stationary
state requires the absence of a static electric field in the bulk. If
the sample is connected to a resistive circuit, the condensate
therefore acquires the momentum that corresponds to
$\A_{\rm dc}=\jj_{\rm dc}/Q_s$, and the total direct current vanishes.
The rectified current is compensated by a counterflow of the
condensate, and no static voltage appears. This situation is analogous
to the thermoelectric effect in
superconductors~\cite{Ginzburg2004}, and it was discussed for the
photocurrent of clean noncentrosymmetric superconductors in
Ref.~\cite{Matsyshyn2025}. Above the transition temperature the same
current source produces a voltage.

The rectified current can be detected in three ways. The first is the
transient current after the radiation is switched on, which decays
during the time $(L_k+L_g)/R$, where $L_k$ and $L_g$ are the kinetic and
geometric inductances and $R$ is the resistance of the circuit. The
second is the response to radiation whose intensity is modulated at a
frequency above the inverse of this time. The third is the persistent
current $I_{\rm dc}L_k/(L_k+L_g)$ in a superconducting loop with one
illuminated arm, where $I_{\rm dc}$ is the rectified current integrated
over the width of the arm. The second harmonic is not affected by these
considerations and can be detected by its radiation
(Sec.~\ref{sec:shg}).

\subsection{Magnetic field and exchange field}

The Zeeman energy can be produced by a perpendicular magnetic field
$B$ or by an exchange field. For a magnetic field and the $g$ factor
equal to two, $\DZ=0.058$~meV per tesla, which is $0.08\,T_{c0}$ for
the parameters given above. A perpendicular magnetic field also acts
on the orbital motion. The transformation \eqref{eq:U} changes the
vector potential of a uniform perpendicular field as
$\A(\bm r)\to-\A(-\bm r)$, which leaves the field invariant. The
orbital coupling alone therefore does not produce a second-order
response, and the current remains proportional to $\DZ$. The orbital
effect, however, changes the state of the superconductor. Our results
apply in the vortex state at fields that are small compared with the
upper critical field $B_{c2}(T)$. In this regime the superflow around
the vortices is a source of depairing~\cite{Maki1969}, with the rate of
the order of $\Delta(B/B_{c2})\ln(B_{c2}/B)$. The logarithm in
Eq.~\eqref{eq:Klog} then becomes $\ln(B_{c2}/B)$ up to a constant. The
motion of the vortices in the field of the wave gives a correction of
the relative order of $(B/B_{c2})(\Delta/\omega)$. In gated MoS$_2$ the
upper critical field in the perpendicular orientation is a few
tesla~\cite{Saito2016}. A magnetic field thus gives access to the
regime $\DZ\ll T_{c0}$, in which the response is linear in the field
and is described by Eq.~\eqref{eq:Klin}.

Zeeman energies comparable to $T_{c0}$ require an exchange field, which
can be induced by the proximity to a magnetic
insulator~\cite{Bergeret2018,Zhao2017exchange}. The nonlinear
dependence on the field, the activated behavior at low temperatures,
and the jump at the first-order transition
(Figs.~\ref{fig:static}--\ref{fig:shg}) refer to this realization.

\subsection{Orbital magnetic moment of the valleys}

The band model \eqref{eq:band} does not include the orbital magnetic
moment of the Bloch electrons, which has opposite signs in the two
valleys~\cite{Xiao2012,Kormanyos2015}. In a perpendicular magnetic
field it gives the valley Zeeman term $-\zeta\Delta_V$ with
$\Delta_V=g_v\mu_BB/2$, where $g_v$ is the valley $g$ factor and
$\mu_B$ is the Bohr magneton~\cite{Aivazian2015,Srivastava2015}. This
term is allowed by the symmetry of the crystal and breaks the symmetry
\eqref{eq:U}. Within a pairing channel it is again a shift of the
energy, so that the Zeeman energy in the channel $\eta$ is replaced by
$h_\eta=\DZ+\eta\Delta_V$. In the regime linear in the field the
combination that enters the current becomes
\begin{equation}
\sum_\eta T^\eta_{ijk}h_\eta=6\lambda\big[4\mu\DSO\DZ+2(\mu^2+\DSO^2)\Delta_V\big]t_{ijk}.
\label{eq:valley}
\end{equation}
The second term does not require the Ising splitting. The field
polarizes the valleys directly, and the valleys have opposite warping.
The ratio of the second term to the first one is
\begin{equation}
\frac{\Delta_V}{\DZ}\,\frac{\mu^2+\DSO^2}{2\mu\DSO}\approx19\,\frac{g_v}{g}
\end{equation}
for the parameters of gated MoS$_2$. The $\bm k\cdot\bm p$ estimates of
$g_v$ for the conduction band of MoS$_2$ are of the order of
unity~\cite{Kormanyos2015NJP}. If these values apply at the high
electron densities of the superconducting state, the valley
contribution exceeds the contribution of the spin Zeeman term by an
order of magnitude. The kernels of Sec.~\ref{sec:results} are not
changed in the linear regime, and only the prefactor is modified
according to Eq.~\eqref{eq:valley}. The estimates given above then
underestimate the response to a magnetic field. An exchange field
may also contain a valley-dependent part~\cite{Zhao2017exchange}.
Beyond the linear regime the two channels have different energy shifts
$h_\eta$, which enter both the self-consistency equation and the
occupation factor \eqref{eq:Phi}. The analysis of this case is
left for future work.

\subsection{Spin dependence of the warping}

The symmetry of the crystal allows one more warping term in the
dispersion \eqref{eq:band}, namely $\lambda'\sigma f_{\bm k}$. It has
the same sign in the two valleys and opposite signs for the two spin
projections. This term describes the difference between the warping of
the two spin-split Fermi lines of a valley, and it is not included in
Eq.~\eqref{eq:band}. It is invariant under time reversal and under the
transformation \eqref{eq:U}. A second-order current therefore still
requires the Zeeman field. The two electrons of a pair again have the
same dispersion, which is given by Eq.~\eqref{eq:xieta} with the
replacement $\eta\lambda\to\eta\lambda+\lambda'$. The pairing channels,
the action \eqref{eq:action}, and the kernels of
Sec.~\ref{sec:results} are not changed. The third moment of the
velocity becomes
$T^\eta_{ijk}=6(\eta\lambda+\lambda')\mu_\eta^2\,t_{ijk}$, and
Eq.~\eqref{eq:T3sum} is replaced by
\begin{equation}
\sum_{\eta=\pm}T^\eta_{ijk}=\big[24\lambda\mu\DSO+12\lambda'(\mu^2+\DSO^2)\big]t_{ijk}.
\label{eq:T3spin}
\end{equation}
The amplitude \eqref{eq:calA}, which is common to the current and to
the spin density \eqref{eq:spin}, is then multiplied by the factor
\begin{equation}
1+\frac{\lambda'}{\lambda}\,\frac{\mu^2+\DSO^2}{2\mu\DSO} .
\label{eq:spinwarp}
\end{equation}
The second term in
Eq.~\eqref{eq:T3spin} does not vanish at $\DSO=0$, because the third
moments of the two channels no longer cancel each other. The current
is then not an odd function of $\DSO$. For $\DSO\ll\mu$ the relative
contribution of the spin-dependent warping is of the order of
$(\lambda'/\lambda)(\mu/\DSO)$. A weak spin dependence of the warping
can therefore change the magnitude of the response. Depending on the
relative sign of the two terms in Eq.~\eqref{eq:T3spin}, the response
is enhanced or reduced. We are not aware of estimates of $\lambda'$ at
the electron densities of the superconducting state.

\subsection{Limitations and outlook}

The theory is a mean-field one. Close to the transition temperature the
mean-field response vanishes together with the order parameter, whereas
the contribution of superconducting fluctuations grows. The latter was
studied above $T_c$ in
Refs.~\cite{Parafilo2022,Sonowal2023,deMiranda2026PRB,deMiranda2026AoP}.
The crossover between the two regimes requires a separate analysis.

We neglected intervalley scattering and scattering with spin flip.
These processes mix the two pairing channels, whose third velocity
moments have opposite signs, and are expected to reduce the response.
Spin-flip scattering also rounds the gap edge in the presence of the
Zeeman field. The inclusion of these processes requires an extension
of the sigma model in which the two channels are coupled.

The diffusive approximation holds for $T_{c0}\tau\ll1$. For uniform
fields this restriction can be removed. The corresponding expressions
are given in Appendix~\ref{app:eil}. They show that the gap-edge
logarithm of the rectified current is present at any disorder strength,
and that the second-order current vanishes in the clean limit at
finite frequency. The latter result agrees with
Ref.~\cite{Radkevich2022}.

In summary, we derived the nonlinear sigma model of a disordered Ising
superconductor with trigonal warping and obtained the current of the
second order in the vector potential below the transition temperature.
The result describes the photogalvanic effect, second-harmonic
generation, and the nonreciprocal superfluid density by one kernel,
Eq.~\eqref{eq:K}. The response is carried by thermally excited
quasiparticles and depends on the Zeeman field through their spin
polarization and through the order parameter. This leads to an
activated growth and a jump at the first-order transition at low
temperatures and to a nonmonotonic dependence near the second-order
transition. The rectified current changes sign as a function of
frequency and is logarithmically sensitive to the rounding of the gap
edge, which in the limiting case is provided by the driving field.
Natural extensions of this work are the response of the fourth order,
which contains the dynamics of the order parameter and the
nonequilibrium quasiparticles, the vortex state, and the contribution
of the orbital magnetic moment.

 \begin{acknowledgments}
I am grateful to Maxim Dzero for multiple useful discussions on the topic of nonlinear responses in disordered superconductors, which partly motivated this study.
I am also grateful to Leonid Golub for bringing several important references on the topic to my attention.
The work was supported by NSF Grant No. DMR-2452658 and H. I. Romnes Faculty Fellowship provided by the University of Wisconsin-Madison Office of the Vice Chancellor for Research and Graduate Education with funding from the Wisconsin Alumni Research Foundation. 

The author used the large language model Claude (Anthropic, model Claude Fable 5.2) in this work. Under the author's direction, the model wrote and ran the code for the numerical self-consistent solution of the Usadel equations and the expressions for the current. It produced the figures from these calculations. The general microscopic framework follows the author's earlier work on the topic including methodology. The general results were checked and validated against the known limiting cases. The author conceived and directed the project, verified the results, and takes full responsibility for the content of the paper.
 \end{acknowledgments}

\appendix

\section{Gradient expansion for a noncentrosymmetric Fermi line}\label{app:grad}

In this Appendix we derive the action \eqref{eq:action}. We follow the
derivation of the sigma model for a conventional disordered
superconductor given in Ref.~\cite{Kamenev2009} and indicate the steps
at which the asymmetry of the dispersion enters.

\subsection{Starting point}

Consider the channel $\eta$ and the Nambu spinor
$\Psi=(\psi_\uparrow(\p),\bar\psi_\downarrow(-\p))^T$. According to
Eq.~\eqref{eq:band} the dispersions of the two components are
$\xi_\uparrow(\p)=\xi_\eta(\p)-\DZ$ and
$\xi_\downarrow(\p)=\xi_\eta(-\p)+\DZ$. The quadratic part of the action
is therefore
$\bar\Psi[(\epsilon+\DZ)-\xi_\eta(\p)\hat\tau_3]\Psi$. The hole component
contains the same function $\xi_\eta(\p)$ as the particle component,
because $\xi_\downarrow(-\p)=\xi_\eta(\p)+\DZ$. With the vector
potential and the order parameter the inverse Green's function is
\begin{equation}
\check G^{-1}=\check H-\xi_\eta(\hat\p-e\hat\tau_3\A),
\end{equation}
where $\check H$ is defined in Eq.~\eqref{eq:Hcheck} with
$\epsilon\to i\partial_t$ and $\hat\p=-i\nabla$. The matrix $\hat\tau_3$
acts as the unit matrix in the Keldysh space. The average over the
disorder and the decoupling with the matrix field $\check Q$ are not
changed by the warping, because the impurity potential is the same for
both components of the spinor. This gives~\cite{Kamenev2009}
\begin{align}
iS[\check Q]={}&-\frac{\pi\nu}{4\tau}\Tr\check Q^2\nonumber\\
&+\Tr\ln\Big[\check H-\xi(\hat\p-e\hat\tau_3\A)+\frac{i}{2\tau}\check Q\Big],
\label{eq:trln}
\end{align}
where we omitted the index $\eta$. In the standard case
$\xi(\p)=\xi(-\p)$, and the third moment of the velocity on the Fermi
line vanishes. Here $\langle v_iv_jv_k\rangle=T_{ijk}$ is finite,
Eq.~\eqref{eq:T3}.

\subsection{Rotation and matrix gauge field}

The uniform saddle point of Eq.~\eqref{eq:trln} in the normal state is
$\check\Lambda=\hat\Lambda\otimes\hat\tau_3$, where $\hat\Lambda$ is the
Keldysh matrix with the retarded, advanced, and Keldysh components $1$,
$-1$, and $2\tanh(\epsilon/2T)$. The manifold of the soft modes is
$\check Q=\check R^{-1}\check\Lambda\check R$. We move the rotation
matrices under the trace and obtain
\begin{equation}
iS=\Tr\ln\Big[\check R\check H\check R^{-1}-\xi(\hat\p-\check{\mathbb A})+\frac{i}{2\tau}\check\Lambda\Big],
\end{equation}
\begin{equation}
\check{\mathbb A}_i=i\check R\,\partial_i\check R^{-1}+e\,\check R\hat\tau_3A_i\check R^{-1}.
\label{eq:gaugeA}
\end{equation}
The matrix gauge field $\check{\mathbb A}_i$ is related to the covariant
derivatives of $\check Q$ as
\begin{align}
\check R\,(\dd_i\check Q)\,\check R^{-1}&=-i[\check{\mathbb A}_i,\check\Lambda],\label{eq:dict1}\\
\check R\,(\dd_j\dd_k\check Q)\,\check R^{-1}&=-i[\partial_j\check{\mathbb A}_k,\check\Lambda]-[\check{\mathbb A}_j,[\check{\mathbb A}_k,\check\Lambda]].\label{eq:dict2}
\end{align}
We expand
$\xi(\hat\p-\check{\mathbb A})=\xi(\hat\p)-\vv\cdot\check{\mathbb A}+\ldots$,
where $\vv=\partial_{\p}\xi$ is taken on the Fermi line. The omitted
terms contain the second derivatives of the dispersion. In the third
order they give a contribution of the order of $\nu\tau\lambda\mu$,
which is smaller than the term retained below,
$\nu\tau^2T_{ijk}\sim\nu\tau^2\lambda\mu^2$, by the factor
$1/\mu\tau$. With the Green's function
\begin{equation}
\check{\mathcal G}=\Big[-\xi_{\p}+\frac{i}{2\tau}\check\Lambda\Big]^{-1}=G^R\check P_++G^A\check P_-,
\end{equation}
where $G^{R(A)}=(-\xi_{\p}\pm i/2\tau)^{-1}$ and
$\check P_\pm=\tfrac12(1\pm\check\Lambda)$, the action is
\begin{equation}
iS=\Tr\ln\big[1+\check{\mathcal G}\,\vv\cdot\check{\mathbb A}+\check{\mathcal G}\,\check R\check H\check R^{-1}\big].
\label{eq:lnexp}
\end{equation}

\subsection{Integrals and projections}

The sums over the momentum are calculated as
$\sum_{\p}\to\nu\int d\xi\,\langle\ldots\rangle$, where the angular
brackets denote the average over the Fermi line. The integrals that are
needed are
\begin{align}
&\int\! d\xi\,G^{R(A)}=\mp i\pi,\qquad \int\! d\xi\,G^RG^A=2\pi\tau,\nonumber\\
&\int\! d\xi\,(G^R)^2G^A=-2\pi i\tau^2,\qquad \int\! d\xi\,G^R(G^A)^2=2\pi i\tau^2.
\label{eq:I3}
\end{align}
Integrals of products that contain only retarded or only advanced
functions vanish. The angular averages are $\langle v_i\rangle=0$,
$\langle v_iv_j\rangle=(D/\tau)\delta_{ij}$, and
$\langle v_iv_jv_k\rangle=T_{ijk}$. For any matrix $X$ we define the
projections $X^{ab}=\check P_aX\check P_b$ with $a,b=\pm$. Then
\begin{equation}
[X,\check\Lambda]=-2X^{+-}+2X^{-+}.
\label{eq:blocks}
\end{equation}

\subsection{Terms of the first and second order}

The term of the first order in $\check H$ contains
$\sum_{\p}\check{\mathcal G}=-i\pi\nu\check\Lambda$ and gives
$-i\pi\nu\Tr[\check H\check Q]$. In the second order in
$\check{\mathbb A}$ only the products of a retarded and an advanced
function contribute,
\begin{equation}
-\tfrac12\Tr\big[\check{\mathcal G}v_i\check{\mathbb A}_i\check{\mathcal G}v_j\check{\mathbb A}_j\big]
=-2\pi\nu D\,\Tr\big[\check{\mathbb A}_i^{+-}\check{\mathbb A}_i^{-+}\big].
\end{equation}
From Eqs.~\eqref{eq:dict1} and \eqref{eq:blocks} we have
$\Tr(\dd_i\check Q)^2=8\Tr[\check{\mathbb A}_i^{+-}\check{\mathbb A}_i^{-+}]$.
These two terms reproduce the first two terms of
Eq.~\eqref{eq:action}.

\subsection{Terms of the third order}

Terms with three velocities and three powers of the gauge field or of
the gradients come from two places in the expansion of
Eq.~\eqref{eq:lnexp}.

The first contribution is the term of the third order at coinciding
momenta, $\tfrac13\Tr[(\check{\mathcal G}\vv\cdot\check{\mathbb A})^3]$.
It equals
\begin{equation}
\tfrac13\,\nu T_{ijk}\sum_{a,b,c}\Big(\int\! d\xi\,G^aG^bG^c\Big)\Tr\big[\check P_a\check{\mathbb A}_i\check P_b\check{\mathbb A}_j\check P_c\check{\mathbb A}_k\big].
\end{equation}
The three assignments with two retarded functions give the integral
$-2\pi i\tau^2$ and, by the cyclic property of the trace and the
symmetry of $T_{ijk}$, the same trace
\begin{equation}
U_+=T_{ijk}\Tr\big[\check{\mathbb A}_i^{++}\check{\mathbb A}_j^{+-}\check{\mathbb A}_k^{-+}\big].
\end{equation}
The three assignments with two advanced functions give
$2\pi i\tau^2$ and the trace $U_-$, which is obtained from $U_+$ by the
interchange of the indices $+$ and $-$. The first contribution is
therefore $-2\pi i\nu\tau^2(U_+-U_-)$.

The second contribution is the term of the second order with one
additional gradient. In the momentum representation
\begin{align}
&\Tr\big[\check{\mathcal G}\vv\cdot\check{\mathbb A}\,\check{\mathcal G}\vv\cdot\check{\mathbb A}\big]\nonumber\\
&\quad=\sum_{\p,\q}v_iv_j\,{\rm tr}\big[\check{\mathcal G}(\p+\q)\check{\mathbb A}_i(\q)\check{\mathcal G}(\p)\check{\mathbb A}_j(-\q)\big],
\end{align}
and
$\check{\mathcal G}(\p+\q)=\check{\mathcal G}+\check{\mathcal G}(\vv\cdot\q)\check{\mathcal G}+\ldots$.
The term linear in $\q$ contains
$\check{\mathcal G}^2=(G^R)^2\check P_++(G^A)^2\check P_-$. Using
Eq.~\eqref{eq:I3}, replacing $q_k\check{\mathbb A}(\q)$ by
$-i\partial_k\check{\mathbb A}$, and integrating by parts, we find that
this contribution equals $2\pi\nu\tau^2X$ with
\begin{equation}
X=T_{ijk}\Tr\big[(\partial_k\check{\mathbb A}_i)^{+-}\check{\mathbb A}_j^{-+}\big].
\end{equation}
The sum of the two contributions is
\begin{equation}
iS_3=2\pi\nu\tau^2\big[X-i(U_+-U_-)\big].
\label{eq:S3blocks}
\end{equation}
Neither $X$ nor $U_\pm$ is invariant under the transformation
$\check R\to\check h\check R$ with $[\check h,\check\Lambda]=0$, which
does not change $\check Q$. The combination \eqref{eq:S3blocks} is
invariant.

\subsection{Identification of the invariant}

We now express the trace
$T_{ijk}\Tr[\check Q\,\dd_i\check Q\,\dd_j\dd_k\check Q]$ through the
gauge field. With Eqs.~\eqref{eq:dict1} and \eqref{eq:dict2} it is
\begin{align}
&-T_{ijk}\Tr\big\{\check\Lambda[\check{\mathbb A}_i,\check\Lambda][\partial_j\check{\mathbb A}_k,\check\Lambda]\big\}\nonumber\\
&+iT_{ijk}\Tr\big\{\check\Lambda[\check{\mathbb A}_i,\check\Lambda][\check{\mathbb A}_j,[\check{\mathbb A}_k,\check\Lambda]]\big\}.
\label{eq:twotraces}
\end{align}
In the first trace we use Eq.~\eqref{eq:blocks} and integrate by parts.
The result is $-8X$. In the second trace the off-diagonal projections
of the double commutator are
\begin{align}
[\check{\mathbb A}_j,[\check{\mathbb A}_k,\check\Lambda]]^{-+}
&=2\check{\mathbb A}_j^{--}\check{\mathbb A}_k^{-+}-2\check{\mathbb A}_k^{-+}\check{\mathbb A}_j^{++},\\
[\check{\mathbb A}_j,[\check{\mathbb A}_k,\check\Lambda]]^{+-}
&=-2\check{\mathbb A}_j^{++}\check{\mathbb A}_k^{+-}+2\check{\mathbb A}_k^{+-}\check{\mathbb A}_j^{--}.
\end{align}
Multiplication by $[\check{\mathbb A}_i,\check\Lambda]$ and
$\check\Lambda$ gives $8(U_+-U_-)$ for the trace. Hence
\begin{equation}
T_{ijk}\Tr\big[\check Q\,\dd_i\check Q\,\dd_j\dd_k\check Q\big]=-8X+8i(U_+-U_-).
\end{equation}
Comparison with Eq.~\eqref{eq:S3blocks} gives
\begin{equation}
iS_3=-\frac{\pi\nu}{4}\,\tau^2T_{ijk}\,\Tr\big[\check Q\,\dd_i\check Q\,\dd_j\dd_k\check Q\big],
\end{equation}
which is the third term of Eq.~\eqref{eq:action}. It has the same
numerical prefactor as the diffusion term.

The following terms are neglected. The terms with the curvature of the
dispersion are smaller by $1/\mu\tau$, as explained above. The cross
terms of $\check H$ with three gradients are of the order of
$\nu\tau^3T_{ijk}\epsilon$ and are smaller by $\epsilon\tau$. The terms
of the fourth order in the gradients are even in the velocity and
correct the diffusion term. The massive modes are neglected as in the
standard derivation.

\section{Saddle-point equation and current}\label{app:var}

In this Appendix we derive Eqs.~\eqref{eq:Usadel}--\eqref{eq:current}
from the action \eqref{eq:action}. To shorten the notation we consider
one spatial dimension and denote the covariant derivatives by primes,
$Q'=\dd Q=\nabla Q-ie[A\hat\tau_3,Q]$.
The constraint $Q^2=1$ gives the identities
\begin{align}
&QQ'+Q'Q=0,\qquad QQ''+Q''Q=-2Q'^2,\nonumber\\
&QQ'''+Q'''Q=-3(Q'Q''+Q''Q').
\label{eq:ident}
\end{align}
If the matrices $a$, $b$, and $c$ anticommute with $Q$, then
$\Tr[Q\,a\,b\,c]=0$, which follows from moving $Q$ around the trace.
Therefore $\Tr[QQ'Q'Q']=0$. The trace $\Tr[Q'Q'Q']$ vanishes for the
same reason after the insertion of $Q^2=1$. The trace $\Tr[QQ''']$ is a
total derivative. Thus $\Tr[QQ'Q'']$ is the only invariant with three
derivatives.

The variation that preserves the constraint is $\delta Q=[w,Q]$. After
integration by parts we obtain
\begin{align}
\delta\Tr[Q'^2]&=-4\Tr\{w\,(QQ')'\},\\
\delta\Tr[QQ'Q'']&=\Tr\{w\,[Q,3Q'Q''+[Q,Q''']]\}.
\end{align}
With the help of Eq.~\eqref{eq:ident} the commutator in the last line
is transformed as
\begin{equation}
[Q,3Q'Q''+[Q,Q''']]=4\Big[Q'''+\tfrac32(QQ'Q')'\Big].
\end{equation}
Restoring the indices, we find the variation of the action,
\begin{equation}
\delta S=i\pi\nu\,\Tr\big\{w\big(\dd_i\check{\mathcal J}_i-i[\check H,\check Q]\big)\big\},
\end{equation}
with $\check{\mathcal J}_i$ given by Eq.~\eqref{eq:J}. The condition
$\delta S=0$ for arbitrary $w$ is the Usadel equation
\eqref{eq:Usadel}.

The vector potential enters the action through the covariant derivative
$\dd_iX=\partial_iX-i[a_i,X]$ with $a_i=e\hat\tau_3A_i$. The variation of
the action with respect to $a_i$ is
\begin{equation}
\delta S=-\pi\nu\,\Tr\{\delta a_i\,\check{\mathcal J}_i\}
\end{equation}
with the same matrix current. The electric current is the derivative
of the action with respect to the quantum component of the vector
potential~\cite{Kamenev2009}, $\jj=\tfrac12\delta S/\delta\A^q$, which
gives Eq.~\eqref{eq:current}.

\section{Eilenberger equation and arbitrary disorder}\label{app:eil}

\subsection{Diffusive expansion}

The matrix current \eqref{eq:J} can be derived from the Eilenberger
equation~\cite{Eilenberger1968,Larkin1969} without the use of the sigma
model. For one channel the quasiclassical Green's function
$\check g(\bm n)$, which depends on the direction $\bm n$ on the Fermi
line and obeys $\check g^2=1$, satisfies
\begin{equation}
\vv\cdot\dd\,\check g+\frac{1}{2\tau}\big[\langle\check g\rangle,\check g\big]
-i\big[\check H,\check g\big]=0 .
\label{eq:Eil}
\end{equation}
The equation has the standard form. The warping enters through the
third moment of the velocity. We write
$\check g=\check Q+g_1+g_2+\ldots$, where $\check Q$ is isotropic and
$g_n$ is of the order $n$ in $\tau\,\vv\cdot\dd$, and denote
$\partial_v=\vv\cdot\dd$. The term with $\check H$ is counted as
second order.

In the first order the equation and the normalization condition give
$g_1=-\tau\check Q\partial_v\check Q$. In the second order the
normalization condition is
$\{\check Q,g_2\}=-g_1^2=\tau^2(\partial_v\check Q)^2$. It determines
the part of $g_2$ that commutes with $\check Q$,
$g_2^\parallel=\tfrac12\tau^2\check Q(\partial_v\check Q)^2$. The part
that anticommutes with $\check Q$ follows from the anisotropic part of
the equation,
$g_2^\perp=\tau^2[\partial_v^2\check Q+\check Q(\partial_v\check Q)^2]$,
up to an isotropic term that is included in $\check Q$. Thus
\begin{equation}
g_2=\tau^2\Big[\partial_v^2\check Q+\tfrac32\,\check Q(\partial_v\check Q)^2\Big]-\langle\ldots\rangle .
\label{eq:g2}
\end{equation}
The coefficient $3/2$ is the sum of the contributions of $g_2^\perp$
and $g_2^\parallel$. The average of Eq.~\eqref{eq:Eil} over the Fermi
line in the third order gives
$\dd_i\check{\mathcal J}_i=i[\check H,\check Q]$ with
$\check{\mathcal J}_i=\langle v_i(g_1+g_2)\rangle$, which coincides
with Eqs.~\eqref{eq:Usadel} and \eqref{eq:J}.

For a static uniform superflow with the momentum $\bm p_s$ the
Eilenberger equation is solved at arbitrary $\tau$ in the Matsubara
representation,
\begin{equation}
\check g=\frac{\tilde\epsilon\,\hat\tau_3+\tilde\Delta\,\hat\tau_1}{\sqrt{\tilde\epsilon^2+\tilde\Delta^2}},
\end{equation}
where
$\tilde\epsilon=\epsilon_n-i\DZ+i\vv\cdot\bm p_s+\langle g_3\rangle/2\tau$,
$\tilde\Delta=\Delta+\langle g_1\rangle/2\tau$, and $g_{1,3}$ denote
here the components of $\check g$ at $\hat\tau_{1,3}$. The expansion of
this solution to the second order in $\bm p_s$ gives
\begin{equation}
\langle v_ig_3\rangle^{(2)}=\frac32\,T_{ijk}p_{sj}p_{sk}\,\frac{\varepsilon\Delta^2}{E^3(E+1/2\tau)^2},
\label{eq:exactstatic}
\end{equation}
with $\varepsilon=\epsilon_n-i\DZ$ and
$E=\sqrt{\varepsilon^2+\Delta^2}$. The Zeeman energy enters here with
the sign that corresponds to the spin-up component of the spinor.
Equations \eqref{eq:saddleM} and \eqref{eq:KsBCS} are written in terms
of the complex conjugate quantities. For $\tau\to0$
Eq.~\eqref{eq:exactstatic} reduces to the result of Eq.~\eqref{eq:J}. We verified
Eq.~\eqref{eq:exactstatic} by a numerical solution of the Eilenberger
equation with a self-consistent order parameter. The numerical solution
also confirms that the dependence of the order parameter on the
superflow does not affect the current of the second order.

\subsection{Second-order current at arbitrary disorder}

For uniform fields the second-order current can be found without the
diffusive expansion. Equation~\eqref{eq:Eil} then reads
$[\check H+e(\vv\cdot\A)\hat\tau_3+\tfrac{i}{2\tau}\langle\check g\rangle,\check g]=0$.
The correction of the first order in $\A$ is odd in the velocity and
vanishes after the average over the Fermi line. The correction of the
second order to $\langle\check g\rangle$ is isotropic. As explained in
Sec.~\ref{sec:current}, it does not contribute to the current of the
second order. The current is therefore determined by the triangle
diagram with the equilibrium self-energy, which gives
\begin{align}
\check g^{(2)}&=V_1V_2\,
\frac{M\,Q_1\tilde Q_2Q_3-m_1Q_1-m_2\tilde Q_2-m_3Q_3}{(m_1+m_2)(m_2+m_3)(m_3+m_1)},
\label{eq:ygen}\\
M&=m_1+m_2+m_3 .\nonumber
\end{align}
Here $V_{1,2}=e\vv\cdot\A(\omega_{1,2})$, the indices $1,2,3$ refer to
the energies $\epsilon_{1,2,3}$ of Eq.~\eqref{eq:K}, and
\begin{equation}
m^R_\epsilon=\sqrt{(\epsilon+i0)^2-\Delta^2}+\frac{i}{2\tau},\qquad m^A_\epsilon=-(m^R_\epsilon)^* .
\end{equation}
Equation~\eqref{eq:ygen} holds for each combination of the retarded and
advanced indices. The Keldysh component has the same structure as in
Eq.~\eqref{eq:K}. The current is given by Eq.~\eqref{eq:jfinal} with
the replacement $\tau^2\cK\to\mathcal R$,
\begin{align}
\mathcal R={}&\frac{1}{48\pi T_{c0}}\int\!d\epsilon\,\Big\{\Phi(\epsilon_3)\big[y_{RRR}-y_{RRA}\big]\nonumber\\
&+\Phi(\epsilon_2)\big[y_{RRA}-y_{RAA}\big]\nonumber\\
&+\Phi(\epsilon_1)\big[y_{RAA}-y_{AAA}\big]\Big\}_{\rm sym},
\label{eq:R}
\end{align}
where $y_{abc}$ is one half of the trace of $\hat\tau_3$ with the fraction
in Eq.~\eqref{eq:ygen}. In the limit $m\to i/2\tau$ this expression
reduces to $\tau^2\cK$. In the static limit
\begin{equation}
\mathcal R(0,0)=\frac{T}{4T_{c0}}\sum_{n\ge0}{\rm Im}\,\frac{\varepsilon\Delta^2}{E^3(E+1/2\tau)^2},
\label{eq:Rstatic}
\end{equation}
in agreement with Eq.~\eqref{eq:exactstatic}. For $\tau\to0$ it reduces
to $\tau^2\cK_s$ with $\cK_s$ from Eq.~\eqref{eq:KsBCS}.

Two properties of Eq.~\eqref{eq:R} are relevant for the discussion in
the main text. First, for $\omega_1+\omega_2=0$ and
$|\epsilon|>\Delta$ the factor $1/(m_1^R+m_3^A)$ equals $-i\tau$. The
logarithmic singularity of the rectified current at the gap edge is
therefore present at any disorder strength, and in the regime
$\Delta\tau\gg1$ the rectified current of the thermal quasiparticles
grows with the scattering time. Second, the kernel $\mathcal R$
vanishes for $\omega\tau\to\infty$. In the absence of scattering a
uniform time-dependent vector potential can be removed from the
quasiclassical equation in the second order by a gauge transformation,
and the second-order response to a uniform field is absent, in
agreement with Ref.~\cite{Radkevich2022}. We checked that the numerical
evaluation of Eq.~\eqref{eq:R} reproduces this property and the static
limit \eqref{eq:Rstatic}.

\bibliography{pge_ising}

\end{document}